\documentclass[pra,reprint,twocolumn,amsmath,nofootinbib, amssymb,superscriptaddress]{revtex4-1}
\usepackage{color}

\usepackage{graphicx}
\usepackage{epsfig}
\usepackage{bm}
\usepackage{soul}
\usepackage[normalem]{ulem}

\newcommand{\bra}[1]{\ensuremath{\left\langle{#1}\right\vert}}

\newcommand{\ket}[1]{\ensuremath{\left|{#1}\right\rangle}}

\def\bea{\begin{eqnarray}}
\def\eea{\end{eqnarray}}

\begin{document}

\title{Infrared-visible quantum control scheme for identifying multimode vibronic effects}

\author{James Lim}\email{james.lim@uni-ulm.de}
\affiliation{Institute of Theoretical Physics and IQST, Albert-Einstein Allee 11, Ulm University, 89081 Ulm, Germany}

\author{Seung Hun Choi}
\affiliation{Department of Chemistry, Korea Advanced Institute of Science and Technology (KAIST), Daejeon 34141, Korea}

\author{Nicola Lorenzoni}
\affiliation{Institute of Theoretical Physics and IQST, Albert-Einstein Allee 11, Ulm University, 89081 Ulm, Germany}

\author{Namgee Cho}
\affiliation{Institute of Theoretical Physics and IQST, Albert-Einstein Allee 11, Ulm University, 89081 Ulm, Germany}

\author{Dario~Tamascelli}
\affiliation{Institute of Theoretical Physics and IQST, Albert-Einstein Allee 11, Ulm University, 89081 Ulm, Germany}
\affiliation{Dipartimento di Fisica ``Aldo Pontremoli'', Universit{\`a} degli Studi di Milano, Via Celoria 16, 20133 Milano-Italy}

\author{Young Min Rhee}
\affiliation{Department of Chemistry, Korea Advanced Institute of Science and Technology (KAIST), Daejeon 34141, Korea}

\author{Susana F. Huelga}\email{susana.huelga@uni-ulm.de}
\affiliation{Institute of Theoretical Physics and IQST, Albert-Einstein Allee 11, Ulm University, 89081 Ulm, Germany}

\author{Martin B. Plenio}\email{martin.plenio@uni-ulm.de}
\affiliation{Institute of Theoretical Physics and IQST, Albert-Einstein Allee 11, Ulm University, 89081 Ulm, Germany}

\begin{abstract}

Excitonic states in molecular systems couple to highly structured vibrational environments beyond the weak-coupling regime. Nonperturbative simulations of electronic-vibrational (vibronic) dynamics have revealed that excitonic transitions are influenced not only by resonant vibrational modes but also by the full vibrational environment including off-resonant modes. These multimode vibronic effects influence the interpretation of spectroscopic data and give rise to long-lived excitonic coherences at ambient conditions, not captured by conventional perturbative theories. However, methods for direct experimental verification of such effects are currently lacking. Here we propose a quantum control scheme using a sequence of infrared (IR) and visible pulses to unambiguously demonstrate the existence of multimode vibronic effects.

\end{abstract}

\maketitle

{\it Introduction.---}Vibronic interactions are a ubiquitous feature of electronic excitation transfer in molecular systems, with vibrational dynamics inducing fluctuations in electronic parameters and modulating the electronic energy landscape~\cite{Amerongen2000,Blankenship2002,May2004,RomeroNP2014,FullerNC2014,LimNC2015,BakulinNC2016,DeSioNC2016,DeSioPCCP2017,GhoshN2024}. The vibrational environment is typically characterized by highly structured phonon spectral densities, with electronic-vibration coupling strengths comparable to the intermolecular electronic couplings~\cite{RatsepJL2007,RengerJPCB2012,LeeJPCL2016,KimPCCP2018,MaityPR2023}. Such environments may induce long-lived correlations between excitons and vibrations, rendering perturbative approaches, such as the Lindblad or Redfield equations~\cite{Rivas2012,IshizakiJCP2009}, unreliable for describing the electronic dynamics and its optical responses~\cite{CaycedoNC2022,LorenzoniPRL2024,LorenzoniSciAdv2025}. Recent advances in tensor-network techniques have enabled numerically exact, nonperturbative simulations of electronic dynamics in realistic vibrational environments at finite temperature~\cite{LacroixarXiv2026,ChinJMP2010,SomozaPRL2019,TamascelliPRL2019,LorenzoniarXiv2026}.

Applications of these nonperturbative approaches to photosynthetic pigment-protein complexes (PPCs) have revealed several phenomena that are not captured by conventional perturbative theories~\cite{CaycedoNC2022,LorenzoniPRL2024,LorenzoniSciAdv2025}. For example, the electronic coupling between pigments can be substantially under- or overestimated when experimentally measured absorption spectra are analyzed using perturbative theories rather than accurate nonperturbative tools~\cite{CaycedoNC2022,LorenzoniPRL2024}. Furthermore, nonperturbative simulations of the Fenna-Matthews-Olson (FMO) photosynthetic complex, a widely studied model system in quantum biology~\cite{EngelNature2007,PanitchayangkoonPNAS2009,DuanPNAS2017,ThyrhaugNC2018,MaiuriNC2018}, have shown that excitonic coherences can persist on timescales of excitation energy transfer at both $77\,{\rm K}$ and room temperature~\cite{LorenzoniSciAdv2025}. These long-lived excitonic coherences can exhibit oscillations at frequencies corresponding to excitonic energy gaps, peaks in the experimentally determined phonon spectral density~\cite{RatsepJL2007}, and integer multiples of those peak frequencies. Such behavior is not captured by conventional approaches based on severely coarse-grained spectral densities~\cite{DuanPNAS2017}, which significantly underestimate the lifetime of excitonic coherences~\cite{LorenzoniSciAdv2025}.

These effects arise from multimode vibronic mixing, in which the full vibrational environment shapes excitonic transitions, rather than only a few vibrational modes quasi-resonant with excitonic energy splittings. While such multimode vibronic effects are predicted by accurate microscopic simulations~\cite{CaycedoNC2022,LorenzoniPRL2024,LorenzoniSciAdv2025}, their direct experimental verification remains outstanding. In this work, we propose a quantum-control protocol employing a sequence of IR and visible pulses that enables the direct detection of the multimode vibronic effects.

{\it Model.---}We consider microscopic models of PPCs described by the total Hamiltonian $H=H_e+H_v+H_{e-v}$. The electronic Hamiltonian in the single-excitation subspace is $H_e=\sum_{i=1}^{N}\epsilon_i\ket{i}\bra{i}+\sum_{i\neq j}V_{ij}\ket{i}\bra{j}$, where $\ket{i}$, with $i\in\{1,2,\cdots,N\}$, denotes a local electronic excitation on pigment $i$, with site energy $\epsilon_i$ and intersite coupling $V_{ij}$. We call the eigenstates of $H_e$ exciton states, which are superpositions of the local excitations $\ket{i}$, and the energy gaps between them excitonic splittings. The vibrational Hamiltonian is modeled by $H_v=\sum_{i=1}^{N}\sum_k\omega_k b^\dagger_{ik}b_{ik}$, and the vibronic interaction by $H_{e-v}=\sum_{i=1}^{N}\ket{i}\bra{i}\sum_{k} g_{k}(b_{ik}+b_{ik}^\dagger)$, where $b_{ik}^\dagger$ and $b_{ik}$ are the creation and annihilation operators of the $k$-th vibrational mode with frequency $\omega_k$, locally coupled to site $i$. The vibronic couplings $g_{k}=\omega_k\sqrt{s_{k}}$ are quantified by the Huang-Rhys factors $s_{k}$, typically of order $0.01$.

We assume the PPC is initially in its global electronic ground state $\ket{0}$, with the vibrational modes in a thermal state $\rho_{\rm th}(T)$ at temperature $T$. The system is first excited by an IR pulse, which leaves the electronic state unchanged but drives the vibrational modes out of thermal equilibrium. This interaction is described by $H_{\rm ir}(t) = -\sum_{i=1}^{N} \boldsymbol{\mu}_{i}^{(g)}\cdot {\bf E}_{\rm ir}(t) \ket{0}\bra{0}$, where ${\bf E}_{\rm ir}(t)$ is the IR electric field, and $\boldsymbol{\mu}_{i}^{(g)}$ is the ground-state dipole moment of site $i$ with its orientation set by that of the corresponding pigment. We approximate the ground-state dipole as $\boldsymbol{\mu}_{i}^{(g)}\approx \boldsymbol{\mu}_{i0}^{(g)} +\sum_k\boldsymbol{\mu}_{ik}^{(g)}(b_{ik}+b_{ik}^\dagger)$, where $\boldsymbol{\mu}_{i0}^{(g)}$ is the static component and $\boldsymbol{\mu}_{ik}^{(g)}$ describes the modulation induced by the vibrational mode $k$ of site $i$~\cite{Hamm2011}.

{\it Effective electronic Hamiltonian for IR effects.---}As shown in Sec.~I of the SM, the initial thermal state $\rho_{{\rm th}}(T)\propto {\rm e}^{-H_v/k_B T}$ of the vibrational modes is displaced by the IR pulse, resulting in $D^\dagger \rho_{{\rm th}}(T)D$, where $D=\bigotimes_{i,k}D_{ik}(\beta_{ik})$, with $D_{ik}(\beta_{ik})={\rm e}^{\beta_{ik}b_{ik}^\dagger-\beta_{ik}^* b_{ik}}$, is a unitary displacement operator with amplitudes
\begin{align}
    \beta_{ik}= -{\rm i}\int_{t_0}^{0}dt' (\boldsymbol{\mu}_{ik}^{(g)}\cdot{\bf E}_{\rm ir}(t')){\rm e}^{{\rm i} \omega_k t'},
\end{align}
assuming that the IR pulse is applied over a finite time window $t_0\le t\le 0$. For a Gaussian IR pulse with central frequency $\Omega_{\rm ir}$, duration $\sigma_{\rm ir}$, and linear polarization ${\bf e}_{\rm ir}$, whose envelope reaches its maximum $A_{\rm ir}$ at time $\tau_{\rm ir}\le -3\sigma_{\rm ir}<0$ and is therefore essentially confined to the negative-time window $t<0$, the displacement amplitude is approximately given by $\beta_{ik}\propto (\boldsymbol{\mu}_{ik}^{(g)}\cdot{\bf e}_{\rm ir}){\rm e}^{{\rm i}\omega_k \tau_{\rm ir}+{\rm i}\phi_{\rm ir}-\sigma_{\rm ir}^2 (\omega_k-\Omega_{\rm ir})^2 / 2}$ when the integral is approximately evaluated using infinite temporal support and $\sigma_{\rm ir}^2\omega_k\Omega_{\rm ir}\gg 1$. Throughout this work, $\tau_{\rm ir}=-3\sigma_{\rm ir}$, unless stated otherwise. The mean phonon number created by the IR pulse is given by $\langle \delta n_{\rm ir}\rangle ={\rm Tr}[n(D^\dagger\rho_{\rm th}(T)D-\rho_{\rm th}(T))]=\sum_{i,k}|\beta_{ik}|^2$, where $n=\sum_{i,k}b_{ik}^\dagger b_{ik}$.

The influence of the displaced vibrational thermal state $D^\dagger \rho_{{\rm th}}(T)D$ on the reduced electronic dynamics can be described exactly by introducing a time-dependent term in the electronic Hamiltonian,
\begin{align}
\tilde{H}_e= H_e-\sum_{i=1}^{N}\ket{i}\bra{i}\sum_{k}g_{k}(\beta_{ik}{\rm e}^{-{\rm i}\omega_k t}+\beta_{ik}^* {\rm e}^{{\rm i}\omega_k t}),\label{eq:effective_term}
\end{align}
while retaining the original $H_v$ and $H_{e-v}$, and assuming the thermal vibrational state $\rho_{\rm th}(T)$ at the initial time. This can be obtained from the Glauber transformation by applying a time-dependent unitary displacement operator $W(t)\equiv\bigotimes_{ik}D_{ik}(\beta_{ik}{\rm e}^{-{\rm i}\omega_k t})$ to the total electronic-vibrational state and deriving an effective Hamiltonian that governs the dynamics of the reduced electronic state (see Sec.~II of the SM). This implies that existing nonperturbative methods~\cite{LacroixarXiv2026,SomozaPRL2019,TamascelliPRL2019,TanimuraJPSJ1989}, which assume thermal equilibrium of the bosonic environment at the initial time, can be employed to accurately simulate the reduced electronic dynamics and their optical responses in the presence of the IR excitation prior to visible-pulse-based spectroscopic measurements by incorporating the time-dependent term in Eq.~(\ref{eq:effective_term}).

\begin{figure}
\includegraphics[width=1.0\linewidth]{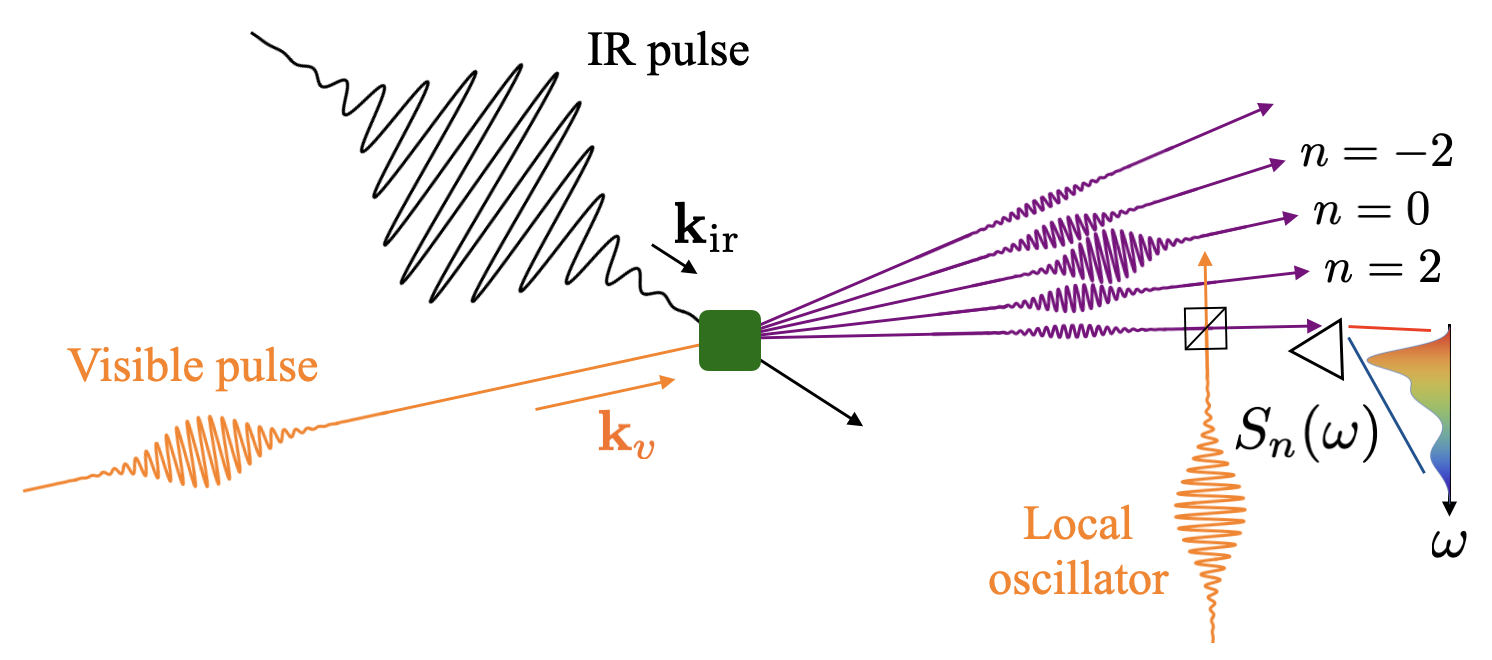}
    \caption{Schematic representation of an IR-visible quantum control scheme. A molecular ensemble is excited first by an IR pulse and subsequently by a visible pulse. The emitted signals propagate along phase-matching directions ${\bf k}_v+n {\bf k}_{\rm ir}$, with $n \in \mathbb{Z}$. For $n=0$, the signal interferes with the transmitted visible pulse, allowing access to ${\rm Re}[S_0(\omega)]$, while ${\rm Im}[S_0(\omega)]$ is obtained via Kramers-Kronig relations. For $n\neq 0$, the complex-valued spectrum $S_n(\omega)$ is obtained by homodyne detection, e.g., by interfering the signal with a local oscillator at a beam splitter.}
    \label{fig1}
\end{figure}

{\it IR-visible quantum control.---}As schematically shown in Fig.~\ref{fig1}, we assume that a molecular ensemble is excited first by an IR pulse and subsequently by a visible pulse, with negligible temporal overlap between the pulses. For simplicity, we assume that both the IR and visible pulses are polarized in the same direction and consider a non-collinear geometry in which the IR and the visible pulses have non-parallel wave vectors ${\bf k}_{\rm ir}$ and ${\bf k}_{v}$. We consider the first order signal induced by the visible pulse in the limit where the visible-pulse light-matter interaction is sufficiently weak to be treated perturbatively. In contrast, we impose no restriction on the intensity of the IR pulse, which is quantified by the number of vibrational excitations created by the IR pulse in individual vibrational modes, allowing us to assess the validity of the harmonic approximation for each mode. As detailed in Sec.~III of the SM, the molecular polarization, treated nonperturbatively with respect to the IR pulse and perturbatively with respect to the visible pulse, can generate signals propagating in multiple phase-matching directions ${\bf k}_{v}+n{\bf k}_{\rm ir}$, where $n$ is an integer. The signal associated with a given value of $n$ originates from the spatial coherence of the form ${\rm e}^{{\rm i}({\bf k}_{v}+n{\bf k}_{\rm ir})\cdot{\bf r}}$ imprinted on the molecular ensemble by the pulses, where ${\bf r}$ denotes the position of a molecule. This implies that the spectrum $S_n(\omega)$ measured at a phase-matching direction ${\bf k}_{v}+n{\bf k}_{\rm ir}$ can be expressed as
\begin{align}
    S_n(\omega)=(2\pi)^{-1}\int_{0}^{2\pi}d\phi_{\rm ir} \,{\rm e}^{-{\rm i}n\phi_{\rm ir}}S(\omega;\phi_{\rm ir}),
\end{align}
where $S(\omega;\phi_{\rm ir})$ is the spectrum originating from a sub-ensemble of molecules excited by the IR electric field ${\bf E}_{\rm ir}(t)$ with the phase $\phi_{\rm ir}={\bf k}_{\rm ir}\cdot{\bf r}$. When the IR pulse is absent, i.e., in the limit $|{\bf E}_{\rm ir}(t)|\rightarrow 0$, $S(\omega;\phi_{\rm ir})$ becomes independent of $\phi_{\rm ir}$, so that $S_{n}(\omega)=0$ for all $n\neq 0$, and $S_{0}(\omega)$ reduces to the standard linear absorption spectrum. When the IR pulse is present, the spectrum $S(\omega;\phi_{\rm ir})$ associated with a sub-ensemble characterized by a specific $\phi_{\rm ir}$ can be obtained via the inverse Fourier transform of experimentally measured spectra $S_n(\omega)$, i.e., $S(\omega;\phi_{\rm ir})=\sum_{n\in \mathbb{Z}}{\rm e}^{{\rm i}n\phi_{\rm ir}}S_{n}(\omega)$. For isotropic samples, $S_{n}(\omega)$ vanish for every odd $n$.

\begin{figure*}[t]
\includegraphics[width=1.0\linewidth]{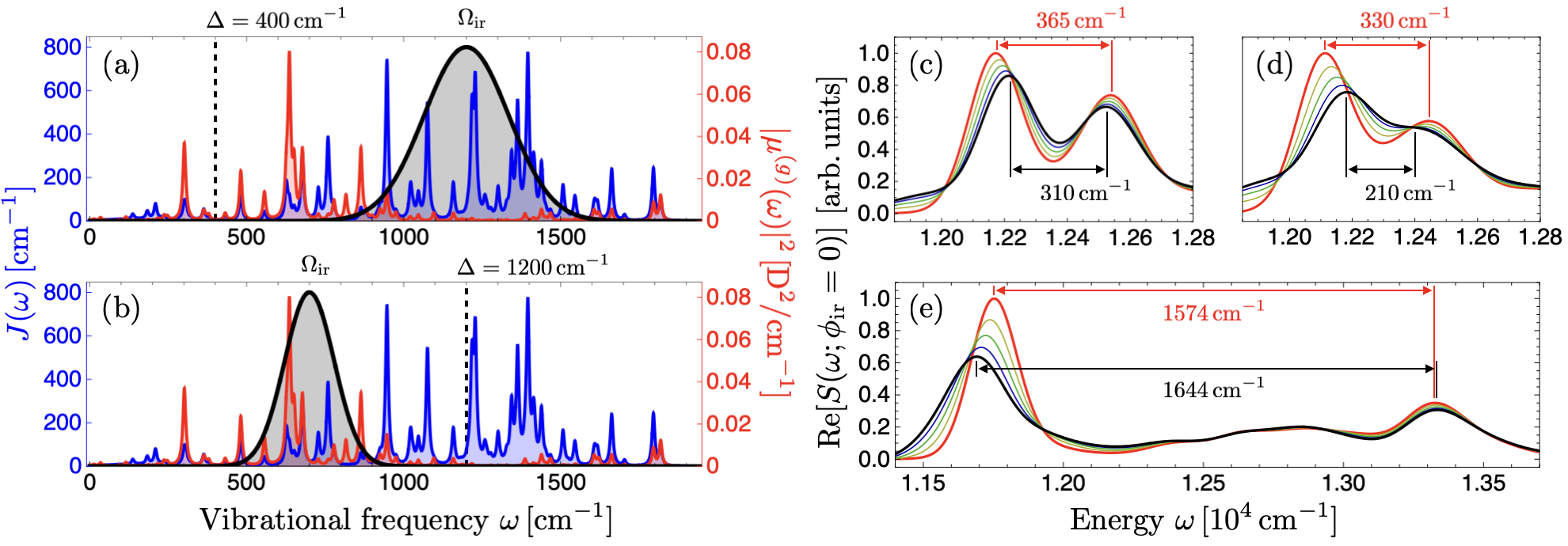}
    \caption{(a,b) Phonon spectral density $J(\omega)$ (blue), and the squared magnitude of the dynamic component of the ground-state dipole moment, $|\mu^{(g)}(\omega)|^2$ (red), of BChl{\it a} pigment are shown (see Sec.~IV of the SM for more details). In (a) and (b), the excitonic splitting of the dimer is $\Delta= 400$ and $1200\,{\rm cm}^{-1}$, respectively, as indicated by the vertical black dashed lines. Intra-pigment vibrational modes with frequencies detuned from $\Delta$ are excited by an IR pulse with central frequency $\Omega_{\rm ir}=1200$ and $700\,{\rm cm}^{-1}$ in (a) and (b), respectively, with peak intensities $I_{\rm peak}\approx \delta n_{\rm max} (8.3\times 10^{11})\,{\rm W/cm^2}$ and $\delta n_{\rm max} (5.1\times 10^{10})\,{\rm W/cm^2}$, and the corresponding IR frequency spectra shown by the black solid lines. (c) The real part of the $S(\omega;\phi_{\rm ir}=0)$ spectra at $T=77\,{\rm K}$ for controlled IR pulse intensities ($\delta n_{\rm max}\in\{0,1,2,3,4\}$, corresponding to red, yellow, green, blue, and black, respectively), when $\Delta=400\,{\rm cm}^{-1}$. (d) The $S(\omega;\phi_{\rm ir}=0)$ spectra when the overall vibronic coupling strengths are enhanced based on the experimentally estimated total Huang-Rhys factor (see the main text). (e) The $S(\omega;\phi_{\rm ir}=0)$ spectra when $\Delta=1200\,{\rm cm}^{-1}$ and the overall vibronic coupling strengths are enhanced as in (d). All the $S(\omega;\phi_{\rm ir}=0)$ spectra were obtained using the nonperturbative hierarchical equations of motion (HEOM) method~\cite{CaycedoNC2022,TanimuraJPSJ1989} (see Sec.~IV of the SM for more details).}
    \label{fig2}
\end{figure*}

To examine the influence of the IR pulse on the $S(\omega;\phi_{\rm ir})$ spectra, we consider a dimeric system ($N=2$) with parameter values typical of PPCs, as detailed in Sec.~IV of the SM. In the main text, we assume perfectly correlated Gaussian static disorder: the average site energy \((\epsilon_1+\epsilon_2)/2\) is sampled from a Gaussian distribution with a mean of \(12500\,\mathrm{cm}^{-1}\) and a standard deviation of \(80\,\mathrm{cm}^{-1}\) \cite{CaycedoNC2022,LorenzoniSciAdv2025}, while the site-energy difference is fixed at \(\epsilon_1-\epsilon_2=0\). Consequently, the excitonic splitting is identical for all realizations, $\Delta=\sqrt{(\epsilon_1-\epsilon_2)^2+4V_{12}^2}=2|V_{12}|$, thereby simplifying the analysis, while the ensemble-averaged optical coherences determining the $S(\omega;\phi_{\rm ir})$ spectra decay within $\sim 300\,{\rm fs}$. In the SM, we consider uncorrelated static disorder in the site energies, a more common model for PPCs. This leads to a finite distribution of the excitonic splitting $\Delta$, but nevertheless yields qualitatively similar results to those obtained with the correlated static disorder, as discussed later. We consider several values of the intersite coupling $V_{12}$ in the range $100\,{\rm cm}^{-1}\lesssim |V_{12}|\lesssim 600\,{\rm cm}^{-1}$, typical of PPCs. The transition dipole moments $\boldsymbol{\mu}_{1}$ and $\boldsymbol{\mu}_{2}$ between the electronic ground and excited states of each site, which determine the interaction with the visible pulse, are chosen to be orthogonal, and isotropic samples are considered in the simulations of the $S(\omega;\phi_{\rm ir})$ spectra.

We assume that each site is coupled to a local vibrational environment. The phonon spectral density $J(\omega)=\sum_{k}g_{k}^{2}\delta(\omega-\omega_k)$, is modeled by the 116 intra-pigment vibrational modes of BChl{\it a} pigment computed using first-principles methods (DFT/TDDFT with CAM-B3LYP/6-31+G** basis set~\cite{JingJPCB2012,EpifanovskyJCP2021,LeePRB1988,BeckeJCP1993,YanaiCPL2004,ReimersSP2013,RatsepJCP2011}) together with a sub-Ohmic spectral density describing low-frequency protein modes, as shown in blue in Fig.~\ref{fig2}(a). Each intra-pigment mode is described by a Lorentzian spectral density to account for vibrational relaxation on a picosecond time scale~\cite{SomozaPRL2019,TamascelliPRL2019,CaycedoNC2022,LorenzoniPRL2024,LorenzoniSciAdv2025}. The squared magnitude of the dynamic component of the ground-state dipole moment, defined as $|\mu^{(g)}(\omega)|^2=\sum_{k=1}^{116}|\mu_{ik}^{(g)}|^2 L_{k}(\omega)$ with normalized Lorentzian functions $L_{k}(\omega)$ satisfying $\int_{0}^{\infty}d\omega L_k(\omega)=1$, is shown in red in Fig.~\ref{fig2}(a). This quantity characterizes the coupling strength between the intra-pigment vibrational modes and the IR pulse.

To investigate how the IR excitation of the intra-pigment vibrational modes, detuned from the excitonic splitting $\Delta$, affects the electronic dynamics and optical spectra, we consider a Gaussian IR pulse with a controlled central frequency $\Omega_{\rm ir}$ and a pulse duration $\sigma_{\rm ir}=2\pi\Omega_{\rm ir}^{-1}$, unless stated otherwise. In the main text, we consider $(V_{12},\Omega_{\rm ir})=(200,1200)$ and $(600,700)\,{\rm cm}^{-1}$, as shown in Figs.~\ref{fig2}(a) and (b), respectively, with $\Delta= 2|V_{12}|$. The $S(\omega;\phi_{\rm ir})$ spectra for other model parameters are provided in the SM. The intensity of the IR pulse is quantified by the maximum of the mean phonon numbers of individual intra-pigment modes generated by the IR pulse for isotropic samples, denoted by $\delta n_{\rm max}$.

In Fig.~\ref{fig2}(c), the ensemble-averaged $S(\omega;\phi_{\rm ir}=0)$ spectra over static disorder and molecular orientations are shown for $\Delta=2 V_{12} = 400\,{\rm cm}^{-1}$. In the absence of the IR pulse, the energy gap between the main absorption peaks is approximately $365\,{\rm cm}^{-1}$, as shown in red, which is smaller than the excitonic splitting $\Delta$. This is in line with Ref.~\cite{CaycedoNC2022}, where it is demonstrated that for a dimeric system with a small excitonic splitting, such as water-soluble chlorophyll-binding protein (WSCP) from cauliflower, relatively high-frequency intra-pigment vibrational modes reduce the energy gap between absorption peaks, making it smaller than the excitonic splitting $\Delta$. In Fig.~\ref{fig2}(c), the $S(\omega;\phi_{\rm ir}=0)$ spectra are displayed for different IR pulse intensities, shown in yellow, green, blue, and black, corresponding to $\delta n_{\rm max}\in\{1,2,3,4\}$, respectively. When $\delta n_{\rm max}=1$, approximately seven phonons are created per site by the IR pulse for isotropic samples (i.e., $\langle \delta n_{\rm ir}\rangle_{\rm iso}/2\approx 7$), distributed among several tens of intrapigment modes within the IR pulse bandwidth (see Sec.~IV of the SM). For $\delta n_{\rm max}=1$, where vibrational modes are well described as harmonic oscillators, the energy gap between the main peaks in the $S(\omega;\phi_{\rm ir}=0)$ spectra is reduced by $\sim 10\,{\rm cm}^{-1}$, which is experimentally resolvable. Notably, as the IR pulse intensity increases, the energy gap gradually decreases from $365\,{\rm cm}^{-1}$ (no IR pulse) to $310\,{\rm cm}^{-1}$ ($\delta n_{\rm max}=4$). The peak intensity $I_{\rm peak}=c\epsilon_0 A_{\rm ir}^2/2$ of the IR pulse considered in this work is on the order of $10^{10}$--$10^{12}\,{\rm W/cm^2}$, which is experimentally achievable~\cite{LiangNC2017,ChenOE2019,WilsonSR2019}. This implies that the IR excitation of the intra-pigment vibrational modes with frequencies higher than the excitonic splitting $\Delta$ can further reduce the energy gap between the main peaks in the optical spectra measured via visible pulses. We found similar results for other choices of the model parameters, including excitonic splittings $\Delta=2V_{12}\in\{200,300,400,500\}\,{\rm cm}^{-1}$; IR central frequencies $\Omega_{\rm ir}\in\{800,1000,1200,1400\}\,{\rm cm}^{-1}$; pulse durations $\sigma_{\rm ir}=2\pi\Omega_{\rm ir}^{-1}m$ with $m\in\{1,2,3\}$; time delays between the IR and visible pulses, $\tau_{\rm ir}=-m\sigma_{\rm ir}$ with $m\in\{3,4,5,6\}$; and $\phi_{\rm ir}\in\{0,\pi/4,\pi/2,3\pi/4\}$ (see Sec.~V A of the SM). Importantly, for the IR intensities considered in the simulations, the $\phi_{\rm ir}$-dependence of the $S(\omega;\phi_{\rm ir})$ spectra is found to be weak, suggesting that the energy-gap shift induced by the IR pulse could be directly measured from the $S_{0}(\omega)$ spectra in experiments. Qualitatively similar results are obtained for the uncorrelated static disorder model (see Sec.~V B of the SM). It is also found that, when an IR pulse with a longer pulse duration $\sigma_{\rm ir}$ selectively excites a smaller number of vibrational modes, a larger number of IR-induced phonons is required in each individual mode (corresponding to a larger $\delta n_{\rm max}$) to produce an appreciable shift in the energy gap. This suggests that a broadband IR pulse with a short pulse duration $\sigma_{\rm ir}$ is better suited for experimentally studying multimode vibronic effects within the harmonic description of the vibrational modes. Otherwise, anharmonicity in the vibrational dynamics needs to be taken into account, which is beyond the scope of this work.

We next consider the vibronic couplings rescaled to match the total Huang-Rhys factor estimated in experiments. The total Huang-Rhys factor of the 116 intra-pigment vibrational modes obtained from first-principles calculations is approximately $0.2188$. This is smaller than the experimentally estimated total Huang-Rhys factor of 0.4682 for an isolated BChl{\it a} pigment~\cite{ZazubovichJPCB2001}. For pigments embedded in the protein environments of PPCs, the experimentally estimated total Huang-Rhys factors of the intra-pigment modes per site are 0.6766 for WSCP~\cite{PieperJPCB2011} and 0.3190 for the FMO complex~\cite{RatsepJL2007}. In Fig.~\ref{fig2}(d), the Huang-Rhys factors of the 116 modes are rescaled such that their total becomes the experimentally estimated value of 0.4682. This enhancement of the vibronic interaction further suppresses the energy gap between the absorption peaks to $330\,{\rm cm}^{-1}$ in the absence of the IR pulse, as shown in red. For the IR pulse intensities considered in Fig.~\ref{fig2}(c), the energy gaps between the main peaks in the $S(\omega;\phi_{\rm ir}=0)$ spectra decrease further to $210\,{\rm cm}^{-1}$, as shown in Fig.~\ref{fig2}(d). These results demonstrate that an appreciable shift in the energy gap can be observed with a smaller number of IR-induced phonons, corresponding to a smaller $\delta n_{\rm max}$, for molecular systems with stronger vibronic couplings. This is consistent with the IR effect being determined by the product of the vibronic coupling $g_k$ and the square root of the IR-induced phonon number $|\beta_{ik}|^2$, as shown in Eq.~(\ref{eq:effective_term}). This suggests that our IR-visible quantum control scheme can also be applied to other molecular systems exhibiting stronger vibronic couplings than the BChls considered here, such as photosynthetic complexes from marine algae~\cite{BlauPNAS2018} and organic photovoltaic materials~\cite{DeSioNC2016,DeSioPCCP2017}.

So far, we have demonstrated that the energy gap between the main peaks in the optical spectra can be reduced when the intra-pigment vibrational modes with frequencies above the excitonic splitting are excited by an IR pulse prior to the interaction with a visible pulse. We now consider the opposite case where the IR pulse excites relatively low-frequency intra-pigment modes detuned from an excitonic splitting of $\Delta=2V_{12}=1200\,{\rm cm}^{-1}$ (see Fig.~\ref{fig2}(b)). As shown in red in Fig.~\ref{fig2}(e), in the absence of the IR pulse, the energy gap between the main absorption peaks is approximately $1574\,{\rm cm}^{-1}$, which is larger than the excitonic splitting $\Delta$. This is consistent with Ref.~\cite{CaycedoNC2022}, where intra-pigment modes with frequencies lower than the excitonic splitting were shown to increase the energy gap between the main absorption peaks of excitonic character, as observed in the strongly coupled special pair unit of bacterial reaction centres. In the presence of the IR excitation of the relatively low-frequency vibrational modes, the energy gap between the main peaks in the $S(\omega;\phi_{\rm ir}=0)$ spectra gradually increases with the IR pulse intensity, reaching $1644\,{\rm cm}^{-1}$ at $\delta n_{\rm max}=4$. Here, the enhanced Huang-Rhys factors rescaled to reproduce the total Huang-Rhys factor estimated in experiments are considered, as in Fig.~\ref{fig2}(d). Without the rescaling, the energy gap gradually increases from $1458\,{\rm cm}^{-1}$ (no IR pulse) to $1483\,{\rm cm}^{-1}$ ($\delta n_{\rm max}=4$), as shown in Sec.~V A of the SM.

\begin{figure}
\includegraphics[width=0.9\linewidth]{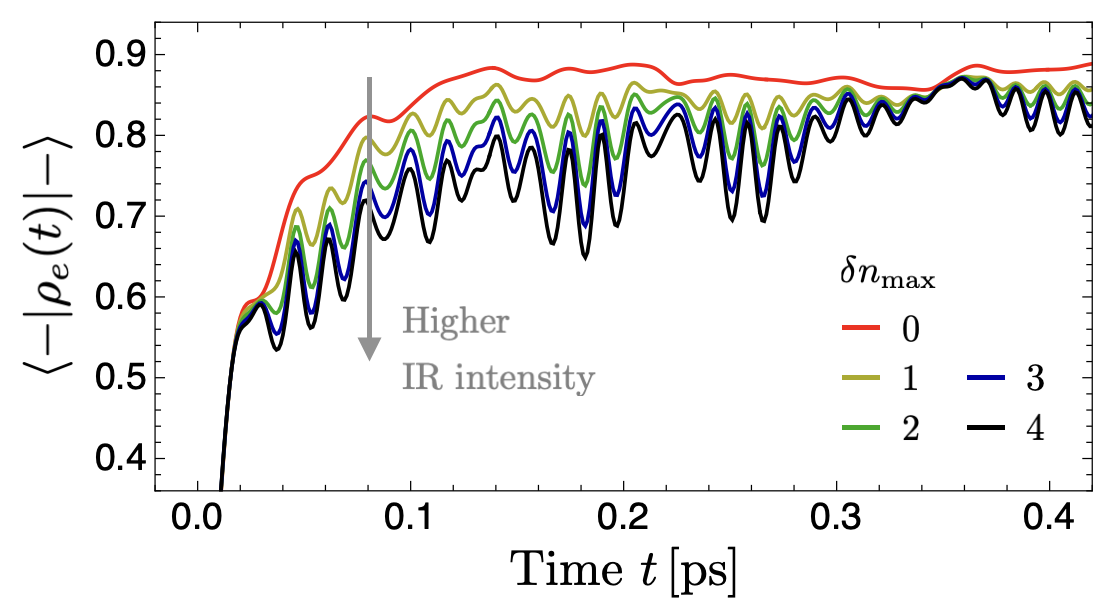}
    \caption{Population dynamics of the lower-energy exciton $\ket{-}$ of a dimeric system when the initial electronic state is the higher-energy exciton $\ket{+}$, defined as $\ket{\pm}=(\ket{1}\pm\ket{2})/\sqrt{2}$, and the vibrational modes are initially in the displaced thermal states $D^\dagger \rho_{\rm th}(T)D$ induced by an IR pulse. Here, the model parameters considered in Fig.~\ref{fig2}(d) are employed, including orientational averaging (i.e., isotropic samples). These results were obtained using the nonperturbative dissipation-assisted matrix product factorization (DAMPF) method~\cite{LorenzoniPRL2024,SomozaPRL2019}.}
    \label{fig3}
\end{figure}

{\it Conclusion and outlook.---}In this work, we have proposed a quantum control scheme in which IR excitation of intra-pigment vibrational modes detuned from an excitonic splitting modulates the energy gap between resonances in optical spectra measured with visible pulses. This provides a route to testing the nonperturbative influence of vibrational environments on electronic dynamics in molecular systems~\cite{CaycedoNC2022,LorenzoniPRL2024,LorenzoniSciAdv2025}. The time-delayed sequence of IR and visible pulses required for this scheme has been implemented in existing experiments, such as two-dimensional vibrational-electronic~\cite{CourtneyJCP2015} and electronic-vibrational spectroscopy~\cite{OliverPNAS2014,ArsenaultNC2020,ArsenaultJCP2021,ZhangJPCB2026}.

Our scheme can be further extended by introducing additional visible pulses with controlled time delays, enabling nonlinear optical spectroscopy (e.g., pump-probe or two-dimensional electronic spectroscopy~\cite{Mukamel1995,JonasARPC2003}) of molecular ensembles pre-excited by an IR pulse. Such measurements could reveal whether and how off-resonant vibrational modes with frequencies detuned from excitonic splittings influence electronic excitation transfer through nonperturbative vibronic interactions. This influence could be reflected in experimental data as IR-pulse-dependent modifications of the rates associated with exponential components in nonlinear spectra, which are often interpreted in terms of energy-transfer time scales. As shown in Fig.~\ref{fig3}, the exciton population dynamics of the model dimer system of Fig.~\ref{fig2} depend substantially on the properties of the IR pulse, which modify the initial vibrational states of the off-resonant vibrational modes. These results suggest that extending our quantum control scheme to nonlinear spectroscopy could provide a means of revealing the nonperturbative nature of vibronic interactions in molecular energy-transfer dynamics.

This work was supported by the ERC Synergy grant HyperQ (grant~no.~856432), the BMBF project PhoQuant (grant~no.~13N16110), the Volkswagenstiftung (grant~no.~0200187), the Next Generation EU via the NQSTI-Spoke1-BaC project QBETTER (contract~no.~PE~0000023-QBETTER), the National Research Foundation of Korea (NRF) grant funded by the Korean government (MSIT) through SRC (No.~RS-2020-NR049542), the state of Baden-W{\" u}rttemberg through bwHPC and the German Research Foundation (DFG) through grant~no.~INST~40/575-1~FUGG (JUSTUS 2 cluster).

\clearpage

\renewcommand{\thefigure}{S\arabic{figure}}
\setcounter{figure}{0}

\renewcommand{\theequation}{S\arabic{equation}}
\setcounter{equation}{0}

\renewcommand{\thesection}{\Roman{section}}
\setcounter{section}{0}

\begin{widetext}

\begin{center}
\textbf{\large Supplemental Material}
\end{center}

\section{Displaced Thermal States Induced by an IR Pulse}\label{sec.S1}

In this work, the interaction between a photosynthetic pigment-protein complex (PPC) consisting of $N$ pigments and an infrared (IR) pulse is modeled as
\begin{align}
    H_v+H_{\rm ir}(t) = \sum_{i=1}^N\sum_k \omega_k b_{ik}^\dagger b_{ik} - \sum_{i=1}^N \left(\boldsymbol{\mu}_{i0}^{(g)} +\sum_k\boldsymbol{\mu}_{ik}^{(g)}(b_{ik}+b_{ik}^\dagger)\right)\cdot {\bf E}_{\rm ir}(t)\ket{0}\bra{0},
\end{align}
which perturbs the vibrational modes, while the PPC remains in its global electronic ground state $\ket{0}$. The term depending on the static dipole moment $\boldsymbol{\mu}_{i0}^{(g)}$ is proportional to the identity operator on the vibrational Hilbert space. As a result, it only induces a global phase, which has no observable consequences and can therefore be neglected. Furthermore, the Hamiltonian does not include any coupling between different vibrational modes. Consequently, if the vibrational environment is initially in a thermal state at temperature $T$, the vibrational modes remain uncorrelated at all times:
\begin{align}
    \rho_{\rm th}(T)=\bigotimes_{i,k} \rho_{{\rm th},ik}(T)\xrightarrow{t}\bigotimes_{i,k} \rho_{ik}(t,T),
\end{align}
where $\rho_{{\rm th},ik}(T)\propto {\rm exp}(-\omega_k b_{ik}^\dagger b_{ik} / k_B T)$ is the thermal state of the $k$-th vibrational mode of site $i$. Therefore, the dynamics of each mode under the IR pulse can be computed independently, and the $k$-th vibrational mode of site $i$ evolves according to the Hamiltonian
\begin{align}
    H_{ik}=\omega_k b_{ik}^\dagger b_{ik}-(\boldsymbol{\mu}_{ik}^{(g)}\cdot {\bf E}_{\rm ir}(t)) (b_{ik}+b_{ik}^\dagger).
\end{align}

We now derive the analytical form of the vibrational dynamics under the IR pulse. In the Schr{\" o}dinger picture, the initial vibrational state at time $t_0$ is modeled as a thermal state $\rho(t_0)=\rho_{{\rm th}}(T)\propto {\rm exp}(-\omega_k b_{ik}^\dagger b_{ik} / k_B T)$ at temperature $T$. In the interaction picture, the density matrix at time $t$ is defined as $\rho_I(t)={\rm e}^{{\rm i} H_0 (t-t_0)}\rho(t){\rm e}^{-{\rm i} H_0 (t-t_0)}$ with $t\ge t_0$ and $H_0=\omega_k b_{ik}^\dagger b_{ik}$, and its dynamics is governed by
\begin{align}
    \frac{d}{dt}\rho_I(t)=-{\rm i}[H_1^{(I)}(t),\rho_I(t)],
\end{align}
where $H_1(t)=-(\boldsymbol{\mu}_{ik}^{(g)}\cdot {\bf E}_{\rm ir}(t)) (b_{ik}+b_{ik}^\dagger)$ is expressed in the interaction picture as
\begin{align}
    H_1^{(I)}(t) &= {\rm e}^{{\rm i} H_0 (t-t_0)} H_1(t) {\rm e}^{-{\rm i} H_0 (t-t_0)} = \alpha_{ik}^{*}(t)b_{ik} + \alpha_{ik}(t)b_{ik}^\dagger,
\end{align}
with $\alpha_{ik}(t)=-(\boldsymbol{\mu}_{ik}^{(g)} \cdot {\bf E}_{\rm ir}(t)){\rm e}^{{\rm i} \omega_k (t-t_0)}$. The time evolution of $\rho_I(t')$ over an infinitesimal interval $dt$ is described by the infinitesimal time-evolution operator $U(t'+dt,t')={\rm e}^{-{\rm i} H_1^{(I)}(t')dt}$. Using the Baker-Hausdorff lemma, one finds
\begin{align}
    U(t'+dt,t') b_{ik} U^\dagger(t'+dt,t') &= b_{ik}+i\alpha_{ik}(t')dt, \\
    U(t'+dt,t') b_{ik}^\dagger U^\dagger(t'+dt,t') &= b_{ik}^\dagger-i\alpha_{ik}^*(t')dt.
\end{align}
By successively applying these infinitesimal operators from the initial time $t_0$ to the final time $t$, the initial thermal state evolves under the IR pulse as
\begin{align}
    \rho_{I}(t) \propto {\rm exp}(-\omega_k (b_{ik}^\dagger+\beta_{I,ik}^*(t)) (b_{ik}+\beta_{I,ik}(t)) / k_B T),
\end{align}
where $\beta_{I,ik}(t)$ is defined as
\begin{align}
    \beta_{I,ik}(t)={\rm i}\int_{t_0}^{t}dt' \alpha_{ik}(t') = -{\rm i} \int_{t_0}^{t}dt' (\boldsymbol{\mu}_{ik}^{(g)} \cdot {\bf E}_{\rm ir}(t')){\rm e}^{{\rm i} \omega_k (t'-t_0)}.
\end{align}
This shows that, in the interaction picture, the IR pulse displaces the initial thermal state by $-\beta_{I,ik}(t)$, which can be described by the unitary displacement operator $D(-\beta_{I,ik}(t))={\rm e}^{-\beta_{I,ik}(t)b_{ik}^\dagger + \beta_{I,ik}^*(t)b_{ik}}$.

In the Schr{\" o}dinger picture, the density matrix at time $t$ is expressed as $\rho(t)={\rm e}^{-{\rm i} H_0 (t-t_0)}\rho_{I}(t){\rm e}^{{\rm i} H_0 (t-t_0)}$ with $H_0 = \omega_k b_{ik}^\dagger b_{ik}$. Using ${\rm e}^{-{\rm i} H_0 (t-t_0)}b_{ik}{\rm e}^{{\rm i} H_0 (t-t_0)}=b_{ik} {\rm e}^{{\rm i}\omega_k (t-t_0)}$ and ${\rm e}^{-{\rm i} H_0 (t-t_0)}b_{ik}^\dagger{\rm e}^{{\rm i} H_0 (t-t_0)}=b_{ik}^\dagger {\rm e}^{-{\rm i}\omega_k (t-t_0)}$, one finds that
\begin{align}
    \rho(t) &\propto {\rm exp}(-\omega_k(b_{ik}^\dagger {\rm e}^{-{\rm i}\omega_k (t-t_0)} + \beta_{I,ik}^*(t))(b_{ik} {\rm e}^{{\rm i}\omega_k (t-t_0)} + \beta_{I,ik}(t))/k_B T)\\
    &={\rm exp}(-\omega_k(b_{ik}^\dagger + \beta_{I,ik}^*(t){\rm e}^{{\rm i}\omega_k (t-t_0)})(b_{ik} + \beta_{I,ik}(t){\rm e}^{-{\rm i}\omega_k (t-t_0)})/k_B T),
\end{align}
which shows that the IR pulse displaces the initial thermal state by $-\beta_{ik}(t)$, defined as
\begin{align}
    \beta_{ik}(t)=\beta_{I,ik}(t){\rm e}^{-{\rm i}\omega_k (t-t_0)} = -{\rm i} {\rm e}^{-{\rm i}\omega_k t} \int_{t_0}^{t}dt' (\boldsymbol{\mu}_{ik}^{(g)} \cdot {\bf E}_{\rm ir}(t')){\rm e}^{{\rm i} \omega_k t'}.
\end{align}

For a Gaussian IR pulse with amplitude $A_{\rm ir}$, linear polarization ${\bf e}_{\rm ir}$, central frequency $\Omega_{\rm ir}$, and duration $\sigma_{\rm ir}$, whose envelope reaches its maximum at time $\tau_{\rm ir}\le -3\sigma_{\rm ir}<0$ and is therefore essentially confined to the negative-time window $t<0$,
\begin{align}
    {\bf E}_{\rm ir}(t)=A_{\rm ir}{\bf e}_{\rm ir}\exp\left(-\frac{(t-\tau_{\rm ir})^2}{2\sigma_{\rm ir}^2}\right)\cos(\Omega_{\rm ir} (t-\tau_{\rm ir})-\phi_{\rm ir}),\label{eq:gaussian_pulse}
\end{align}
the displacement amplitude $\beta_{ik}\equiv\beta_{ik}(0)$ at time $t=0$ is given by
\begin{align}
    \beta_{ik} &=-{\rm i} \int_{-\infty}^{0}dt' (\boldsymbol{\mu}_{ik}^{(g)}\cdot{\bf E}_{\rm ir}(t')){\rm e}^{{\rm i} \omega_k t'} \approx -{\rm i} \int_{-\infty}^{\infty}dt' (\boldsymbol{\mu}_{ik}^{(g)}\cdot{\bf E}_{\rm ir}(t')){\rm e}^{{\rm i} \omega_k t'} \\
    &=-{\rm i}(\boldsymbol{\mu}_{ik}^{(g)}\cdot{\bf e}_{\rm ir})\sqrt{\frac{\pi}{2}}A_{\rm ir}\sigma_{\rm ir}{\rm e}^{{\rm i}\omega_k \tau_{\rm ir}}\sum_{\pm}{\rm e}^{ \mp{\rm i}\phi_{\rm ir}}{\rm e}^{-\sigma_{\rm ir}^2(\omega_k\pm\Omega_{\rm ir})^{2}/2}\\
    &\approx-{\rm i}(\boldsymbol{\mu}_{ik}^{(g)}\cdot{\bf e}_{\rm ir})\sqrt{\frac{\pi}{2}}A_{\rm ir}\sigma_{\rm ir}{\rm e}^{{\rm i}\omega_k\tau_{\rm ir}}{\rm e}^{i\phi_{\rm ir}}{\rm e}^{-\sigma_{\rm ir}^2(\omega_k-\Omega_{\rm ir})^{2}/2},\label{eq:beta_ik_Gaussian_SM}
\end{align}
where the last expression is valid when $\sigma_{\rm ir}^2\omega_k\Omega_{\rm ir}\gg 1$. The spectral intensity of the Gaussian pulse is proportional to ${\rm e}^{-\sigma_{\rm ir}^2(\omega-\Omega_{\rm ir})^2}$, as shown in black in Figs.~2(a) and (b) in the main text and in other supplemental figures. The peak intensity of the IR pulse is given by $I_{\rm peak}=c\epsilon_0 A_{\rm ir}^2/2$.

\section{Effective Description of the IR Excitation}

As shown in Sec.~\ref{sec.S1}, the IR excitation during the time interval $t_0 \le t\le 0$ displaces the initial thermal state of the vibrational environment. This displacement is described by a set of unitary displacement operators $D_{ik}(\beta_{ik})={\rm e}^{\beta_{ik}b_{ik}^\dagger - \beta_{ik}^*b_{ik}}$ acting on each vibrational mode $ik$,
\begin{align}
    \rho_{{\rm th},ik}(T)\xrightarrow{\rm IR}\rho_{ik}(T)=D_{ik}^\dagger(\beta_{ik})\rho_{{\rm th},ik}(T) D_{ik}(\beta_{ik}).
\end{align}
In this work, we employ the Glauber transformation by applying a time-dependent unitary displacement operator $W(t)\equiv\bigotimes_{ik}D_{ik}(\beta_{ik}{\rm e}^{-{\rm i}\omega_k t})$ to the total electronic-vibrational state $\rho(t)$, leading to $\tilde{\rho}(t)=W(t)\rho(t)W^{\dagger}(t)$. Under this transformation, the initial state of a PPC becomes $\tilde{\rho}(0)=\ket{0}\bra{0}\rho_{\rm th}(T)$, where $\ket{0}$ denotes the global electronic ground state and $\rho_{\rm th}(T)$ the thermal state of the vibrational modes, as the IR-induced displacement is compensated by $W(0)$. The reduced electronic state $\rho_e(t)={\rm Tr}_{v}[\rho(t)]$ is invariant under this transformation (i.e., ${\rm Tr}_{v}[\rho(t)]={\rm Tr}_{v}[\tilde{\rho}(t)]$), since $W(t)$ acts only on the vibrational modes. The dynamics of the transformed state $\tilde{\rho}(t)$ is governed by the effective Hamiltonian
\begin{align}
    \tilde{H}=W(t)HW^{\dagger}(t)+{\rm i}\frac{dW(t)}{dt}W^{\dagger}(t),\label{eq:tranformed_H}
\end{align}
where $H$ is the total Hamiltonian of a PPC.

The standard PPC Hamiltonian is modeled as $H=H_e + H_v + H_{e-v}$, where
\begin{align}
    H_e &= \sum_{i=1}^{N}\epsilon_i |i\rangle\langle i|+\sum_{i\neq j}V_{ij}\ket{i}\bra{j},\label{eqSM:H_e_original}\\
    H_v &= \sum_{i=1}^{N}\sum_k \omega_k b^{\dagger}_{ik} b_{ik},\label{eqSM:H_v_original}\\
    H_{e-v} &= \sum_{i=1}^{N}\ket{i}\bra{i}\sum_{k} g_{ik}(b_{ik}+b_{ik}^\dagger),\label{eqSM:H_ev_original}
\end{align}
where $\ket{i}$, with $i\in\{1,2,\cdots,N\}$, denotes a localized electronic excitation at pigment $i$ with site energy $\epsilon_i$ and intersite coupling $V_{ij}$. The vibronic interaction is characterized by phonon spectral densities $J_i(\omega)=\sum_{k} g_{ik}^2 \delta(\omega-\omega_k)$, where $\delta(x)$ denotes the Dirac delta function. In both $H_e$ and $H_{e-v}$, the global electronic ground state $\ket{0}$ is excluded from the summation over $i$, as its energy is taken to be zero and the vibrational coordinates are chosen so that the equilibrium positions of the ground-state potential are at the origin.

Under the transformation $W(t)$, the Hamiltonian terms transform as
\begin{align}
    W(t) H_e W^\dagger(t) &= H_e = \sum_{i=1}^{N}\epsilon_i |i\rangle\langle i|+\sum_{i\neq j}V_{ij}\ket{i}\bra{j},\\
    W(t) H_v W^\dagger(t) &= \sum_{i=1}^{N}\sum_k \omega_k (b^{\dagger}_{ik} - \beta_{ik}^*{\rm e}^{{\rm i}\omega_k t}) (b_{ik} - \beta_{ik}{\rm e}^{-{\rm i}\omega_k t}) \\ &= \sum_{i=1}^{N}\sum_k \omega_k \left(b^{\dagger}_{ik} b_{ik} - \beta_{ik}{\rm e}^{-{\rm i}\omega_k t} b_{ik}^\dagger - \beta_{ik}^*{\rm e}^{{\rm i}\omega_k t} b_{ik} + |\beta_{ik}|^2\right),\\
    W(t) H_{e-v} W^\dagger(t) &= \sum_{i=1}^{N}\ket{i}\bra{i}\sum_{k} g_{ik}(b_{ik}+b_{ik}^\dagger - \beta_{ik}{\rm e}^{-{\rm i}\omega_k t} - \beta_{ik}^* {\rm e}^{{\rm i}\omega_k t}).
\end{align}
Together with the last term in Eq.~(\ref{eq:tranformed_H}), given by
\begin{align}
    {\rm i}\frac{dW(t)}{dt}W^{\dagger}(t) = \sum_{i=1}^{N}\sum_{k}\omega_k (\beta_{ik}{\rm e}^{-{\rm i}\omega_k t} b_{ik}^\dagger + \beta_{ik}^*{\rm e}^{{\rm i}\omega_k t} b_{ik}-|\beta_{ik}|^2),
\end{align}
the effective Hamiltonian $\tilde{H}$ becomes
\begin{align}
    \tilde{H}=H_e + H_v + H_{e-v}-\sum_{i=1}^{N}\ket{i}\bra{i}\sum_{k} g_{ik}(\beta_{ik}{\rm e}^{-{\rm i}\omega_k t} +\beta_{ik}^* {\rm e}^{{\rm i}\omega_k t}).
\end{align}

These results demonstrate that the IR excitation can be effectively described by incorporating the following time-dependent term into the electronic Hamiltonian,
\begin{align}
    H_{e}'(t)=H_{e} -\sum_{i=1}^{N}\ket{i}\bra{i}\sum_{k}g_{ik}(\beta_{ik}{\rm e}^{-i\omega_k t}+\beta_{ik}^* {\rm e}^{i\omega_k t}),\label{eqSM:effective_H_e}
\end{align}
while retaining the standard forms of the vibrational and electronic-vibrational interaction Hamiltonians, i.e., $H_v$ and $H_{e-v}$. We note that even if the original electronic Hamiltonian $H_{e}$ includes additional time-dependent terms, such as the light-matter interaction with visible pulses for $t\ge 0$, the IR-induced time-dependent term in Eq.~(\ref{eqSM:effective_H_e}) can still be derived. Therefore, the effect of the IR excitation prior to subsequent visible-pulse-based spectroscopic measurements can be exactly captured using existing simulation tools, such as nonperturbative methods that assume (undisplaced) thermal states as the initial environmental state, by considering the effective electronic Hamiltonian $H_{e}'(t)$ in Eq.~(\ref{eqSM:effective_H_e}).

\subsection{Numerical Example of a Minimal Model}

To demonstrate that vibrational modes perturbed by an IR pulse can be effectively described by the time-dependent electronic Hamiltonian, we present simulation results for a dimeric system consisting of two sites ($N=2$), where each site is coupled to a single local vibrational mode with identical frequency $\omega$ and vibronic coupling $g$ (for simplicity, we omit the mode subscript $k$).

Method 1. The model Hamiltonian is given by $H=H_e+H_v+H_{e-v}$, where
\begin{align}
    H_{e}&=\epsilon_1\ket{1}\bra{1}+\epsilon_2\ket{2}\bra{2}+V_{12}(\ket{1}\bra{2}+\ket{2}\bra{1}),\label{eqSM:example_minimal_H_e}\\
    H_{v}&=\omega b_1^\dagger b_1 + \omega b_2^\dagger b_2,\label{eqSM:example_minimal_H_v}\\
    H_{e-v}&=g\ket{1}\bra{1}(b_1+b_1^\dagger) + g\ket{2}\bra{2}(b_2+b_2^\dagger),\label{eqSM:example_minimal_H_ev}
\end{align}
and the initial state at time $t=0$ is
\begin{align}
    \rho(0)={\cal U}[\ket{0}\bra{0}]\otimes D_1^\dagger(\beta_1)\frac{{\rm e}^{-\omega b_1^\dagger b_1/k_B T}}{Z_1}D_1(\beta_1) \otimes D_2^\dagger(\beta_2)\frac{{\rm e}^{-\omega b_2^\dagger b_2/k_B T}}{Z_2} D_2(\beta_2),
\end{align}
where $Z_i={\rm Tr}[{\rm e}^{-\omega b_i^\dagger b_i/k_B T}]$, $D_i(\beta_i)={\rm e}^{\beta_i b_i^\dagger - \beta_i^* b_i}$, and $\beta_i$ is defined as
\begin{align}
    \beta_i = -{\rm i} \int_{t_0}^{0}dt' (\boldsymbol{\mu}_i\cdot{\bf E}_{\rm ir}(t')){\rm e}^{{\rm i} \omega t'}.
\end{align}
We assume that the initial electronic state at time $t=0$ is the global electronic ground state $\ket{0}$, which is perturbed by a visible pulse represented by a super-operator ${\cal U}$. As an example, we assume that the optical transition occurs instantaneously at the initial time $t=0$, resulting in ${\cal U}[|\ket{0}\bra{0}]=\ket{+}\bra{+}$, where $\ket{+}$ and $\ket{-}$ denote higher-energy and lower-energy exciton states, respectively, (i.e., the eigenstates of the electronic Hamiltonian $H_e$ within the single-excitation subspace, each of which is a superposition of $\ket{1}$ and $\ket{2}$).

Method 2. As an alternative, we consider the effective Hamiltonian $H'(t)=H_{e}'(t)+H_v+H_{e-v}$, where
\begin{align}
    H_{e}'(t)&=H_e-\sum_{i=1}^{2}\ket{i}\bra{i}g(\beta_i{\rm e}^{-i\omega t}+\beta_i^* {\rm e}^{i\omega t}),
\end{align}
and $H_{e}$, $H_v$, and $H_{e-v}$ are defined in Eqs.~(\ref{eqSM:example_minimal_H_e})-(\ref{eqSM:example_minimal_H_ev}). The initial state at time $t=0$ is taken as
\begin{align}
    \rho'(0)={\cal U}[\ket{0}\bra{0}]\otimes \frac{{\rm e}^{-\omega b_1^\dagger b_1/k_B T}}{Z_1}\otimes \frac{{\rm e}^{-\omega b_2^\dagger b_2/k_B T}}{Z_2},
\end{align}
where the vibrational modes are in thermal states without displacement.

In Fig.~\ref{figS1}, the population dynamics $\bra{+}\rho_e(t)\ket{+}$ of the higher-energy exciton state $\ket{+}$, computed by the two methods, are shown in red and black, respectively. The results are in good agreement for all IR-induced displacements $\beta_1=-\beta_2 \in \{0,1,{\rm e}^{{\rm i}\pi/4},{\rm e}^{{\rm i}\pi/2}\}$. Here, the energy gap between exciton states $\ket{+}$ and $\ket{-}$ is $\Delta=200\,{\rm cm}^{-1}$, which is off-resonant with the vibrational frequency $\omega=1000\,{\rm cm}^{-1}$. The vibronic coupling is taken as $g=\omega\sqrt{s}$, with a typical Huang-Rhys factor $s=0.01$ for PPCs. Compared to the case without IR excitation (see Fig.~\ref{figS1}(a)), the population transfer from the higher- to the lower-energy exciton state is enhanced by the IR pulse that adds, on average, one phonon in each local vibrational mode ($|\beta_i|^2=1$, see Figs.~\ref{figS1}(b)-(d)). The effect of the IR excitation depends strongly on the phase of the displacement $\beta_i$. These results demonstrate that the effective Hamiltonian approach with vibrational thermal states (i.e., Method 2) can reproduce the electronic dynamics of the original Hamiltonian model with displaced vibrational thermal states (i.e., Method 1), as established analytically in this section. The two methods also yield identical dynamics for the optical coherences between the electronic ground and excited states when ${\cal U}[\ket{0}\bra{0}]$ includes the coherences between $\ket{0}$ and $\ket{i}$, with $i\in\{1,2\}$ (not shown here).

\begin{figure*}
    \includegraphics[width=1.0\linewidth]{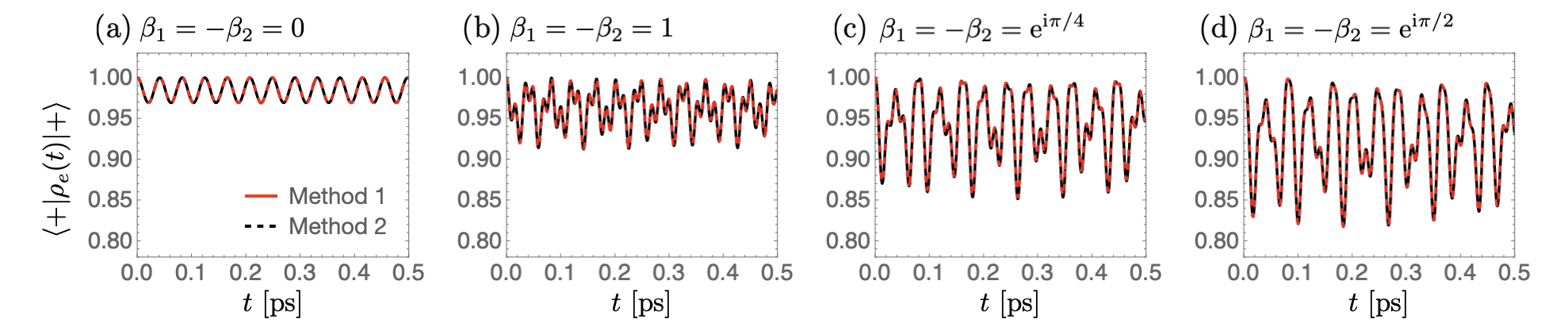}
    \caption{Population dynamics $\bra{+}\rho_e(t)\ket{+}$ of the higher-energy exciton state $\ket{+}$ in a dimeric system with $\epsilon_1=\epsilon_2$ and intersite coupling $V=100\,{\rm cm}^{-1}$, yielding an excitonic splitting of $\Delta=200\,{\rm cm}^{-1}$. Each site is coupled to a local vibrational mode of frequency $\omega=1000\,{\rm cm}^{-1}\gg \Delta$ at room temperature $k_B T=200\,{\rm cm}^{-1}$, with vibronic coupling $g=\omega\sqrt{s}$ and Huang-Rhys factor $s=0.01$. In (a-d), the displacements induced by an IR pulse are taken to be $\beta_1=-\beta_2 \in \{0, 1, e^{i\pi/4}, e^{i\pi/2}\}$, respectively.}
    \label{figS1}
\end{figure*}

\section{Nonperturbative Phase-Matching Condition for the IR Pulse}

In spectroscopic measurements on an ensemble of molecules, a laser pulse with wave vector $\mathbf{k}$ carries phase factors $\mathrm{e}^{\pm {\rm i} \mathbf{k}\cdot\mathbf{r}}$ across molecular positions $\mathbf{r}$, thereby imprinting spatial coherence on the molecular ensemble. The resulting induced polarization $\mathbf{P}(\mathbf{r},t)$ with spatial coherences determines the phase-matching conditions, i.e., the propagation directions of the electric fields generated by the molecular ensemble, which are governed by
\begin{equation}
\nabla^2 \mathbf{E}(\mathbf{r},t)
- c^{-2} \partial_t^2 \mathbf{E}(\mathbf{r},t)
= (\varepsilon_0 c^2)^{-1} \partial_t^2 \mathbf{P}(\mathbf{r},t).\label{eq:eom_for_classical_field}
\end{equation}

In this work, we consider an IR-visible quantum control scheme in which a molecular ensemble is first excited by an IR pulse and subsequently by a visible pulse with a time delay, such that the temporal overlap between the pulses is negligible. We assume a noncollinear setup in which the pulses propagate in different directions, with wave vectors ${\bf k}_{\rm ir}$ and ${\bf k}_{v}$ lying in the $xy$-plane, and share the same polarization along the $z$-direction (i.e., ${\bf e}_{\rm ir}={\bf e}_{v}={\bf e}_z$), as schematically shown in Fig.~1 of the main text. The light-matter interaction induced by the visible pulse is assumed to be weak and well described within perturbation theory. Experimentally, this condition can be achieved by collecting data in a regime where the spectroscopic quantities (e.g., lineshapes) remain invariant upon further reduction of the visible pulse intensity. In contrast, we treat the light-matter interaction induced by the IR pulse nonperturbatively, so that its intensity is not restricted to the weak-coupling regime.

As shown in Sec.~\ref{sec.S1}, the quantum state of the molecule at position ${\bf r}$ and time $t=0$, following excitation by an IR pulse confined to the time window $t_0\le t\le 0$, is given by
\begin{align}
    \rho_{\rm th}^{\rm disp}(\phi_{\rm ir})=\ket{0}\bra{0}D^\dagger\rho_{{\rm th}}(T)D,\label{eq:rho_th_disp}
\end{align}
where $\ket{0}$ denotes the global electronic ground state of the molecule, $\rho_{{\rm th}}(T)\propto {\rm e}^{-H_v/k_B T}$ is the thermal state of the vibrational modes at temperature $T$, and  $D=\bigotimes_{i,k}D_{ik}(\beta_{ik})=\bigotimes_{i,k}{\rm e}^{\beta_{ik}b_{ik}^\dagger-\beta_{ik}^* b_{ik}}$ is a unitary displacement operator with amplitudes
\begin{align}
    \beta_{ik}&= -{\rm i} \int_{t_0}^{0}dt' (\boldsymbol{\mu}_{ik}^{(g)}\cdot{\bf E}_{\rm ir}(t')){\rm e}^{{\rm i} \omega_k t'}.\label{eq:beta_ik_discrete}
\end{align}
For the Gaussian IR pulse in Eq.~(\ref{eq:gaussian_pulse}), the displacement amplitudes are approximately
\begin{align}
\beta_{ik}=-{\rm i}(\boldsymbol{\mu}_{ik}^{(g)}\cdot{\bf e}_{\rm ir})\sqrt{\frac{\pi}{2}}A_{\rm ir}\sigma_{\rm ir}{\rm e}^{-{\rm i}3\sigma_{\rm ir}\omega_k}{\rm e}^{i\phi_{\rm ir}}{\rm e}^{-\sigma_{\rm ir}^2(\omega_k-\Omega_{\rm ir})^{2}/2},\label{eq:beta_gaussian_pulse}
\end{align}
where the phase $\phi_{\rm ir}={\bf k}_{\rm ir}\cdot{\bf r}$ depends on the position ${\bf r}$ of the molecule in the ensemble.

We now consider the light-matter interaction induced by the visible pulse at times $t\ge 0$. For the perturbative description of the light-matter interaction, we decompose the total Hamiltonian into two parts $H=H_0+V(t)$, where $H_0=H_e+H_v+H_{e-v}$ denotes the molecular Hamiltonian including the electronic, vibrational and vibronic components from Eqs.~(\ref{eqSM:H_e_original})-(\ref{eqSM:H_ev_original}), and $V(t)$ is the light-matter interaction Hamiltonian
\begin{align}
    V(t)&=-\sum_{i=1}^{N}(\boldsymbol{\mu}_{i}\cdot {\bf E}_v(t))(\ket{i}\bra{0}+\ket{0}\bra{i})\\
    &=-\sum_{i=1}^{N}(\boldsymbol{\mu}_{i}\cdot {\bf e}_v) A_v(t)({\rm e}^{{\rm i}\Omega_v t-{\rm i}{\bf k}_v \cdot {\bf r}}+{\rm e}^{-{\rm i}\Omega_v t+{\rm i}{\bf k}_v \cdot {\bf r}})(\ket{i}\bra{0}+\ket{0}\bra{i}),\label{eq:light_matter_interaction_term}
\end{align}
where $\boldsymbol{\mu}_{i}$ is the transition dipole moment of site $i$, and ${\bf E}_{v}(t)$ is the electric field of the visible pulse with linear polarization ${\bf e}_v$, envelope function $A_v(t)$, central frequency $\Omega_v$, and wave vector ${\bf k}_v$.

In the interaction picture, the time evolution of the total density matrix is governed by
\begin{align}
    \frac{d}{dt}\rho_I(t)=-{\rm i}[V_I(t),\rho_I(t)],\label{eq:interaction_picture_EOM}
\end{align}
where $\rho_I(t)={\rm e}^{{\rm i}H_0 t}\rho(t){\rm e}^{-{\rm i}H_0 t}$ defines the interaction-picture density matrix in terms of the Schr{\" o}dinger-picture density matrix $\rho(t)$, which satisfies the initial condition $\rho(0)=\rho_{I}(0)=\rho_{\rm th}^{\rm disp}(\phi_{\rm ir})$ (see Eq.~(\ref{eq:rho_th_disp})). The interaction-picture interaction Hamiltonian is given by $V_I(t)={\rm e}^{{\rm i}H_0 t}V(t){\rm e}^{-{\rm i}H_0 t}$. The solution of Eq.~(\ref{eq:interaction_picture_EOM}) is formally expressed as
\begin{align}
    \rho_I(t)=\rho_I(0)-{\rm i}\int_{0}^{t}d\tau [V_I(\tau),\rho_I(\tau)].
\end{align}
By plugging this formal solution into the density matrix term in the commutator, one can obtain the perturbative expansion of the interaction-picture density matrix $\rho_I(t)$,
\begin{align}
    \rho_I(t)=\rho_I(0)+\sum_{n=1}^{\infty}(-{\rm i})^{n}\int_{0}^{t}d\tau_n \int_{0}^{\tau_n}d\tau_{n-1}\cdots \int_{0}^{\tau_2}d\tau_1 [V_I(\tau_n),[V_I(\tau_{n-1}),\cdots [V_{I}(\tau_1),\rho_{I}(0)]\cdots ]].\label{eq:perturbative_expansion}
\end{align}

We now consider the first-order term in $V$ from Eq.~(\ref{eq:perturbative_expansion}), which is described in the Schr{\"o}dinger picture as
\begin{align}
    \rho^{(1)}(t)&=-{\rm i}{\rm e}^{-{\rm i}H_0 t}\int_{0}^{t}d\tau [V_I(\tau),\rho_I(0)]{\rm e}^{iH_0 t}\\
    &=-{\rm i}\int_{0}^{t}d\tau {\rm e}^{-{\rm i}H_0 (t-\tau)} [V(\tau),{\rm e}^{-{\rm i}H_0 \tau}\rho_{\rm th}^{\rm disp}(\phi_{\rm ir}){\rm e}^{{\rm i}H_0 \tau}]{\rm e}^{{\rm i} H_0 (t-\tau)}.\label{eq:Vrho_rhoV}
\end{align}
Here, ${\rm e}^{-{\rm i}H_0 \tau}\rho_{\rm th}^{\rm disp}(\phi_{\rm ir}){\rm e}^{{\rm i}H_0 \tau}$ describes the rotation of the displaced thermal state $\rho_{\rm th}^{\rm disp}$ of vibrational modes in phase space over time $\tau$, until an optical transition from the global electronic ground state $\ket{0}$ to singly excited states $\ket{i}$ with $i\in\{1,2,\cdots,N\}$ occurs via $V(\tau)$ at time $\tau$ (i.e., as a first-order process induced by the light-matter interaction). The remaining unitary operators ${\rm e}^{\pm {\rm i}H_0 (t-\tau)}$ describe the time evolution of the optical coherences between the electronic ground and excited states over a time interval $t-\tau$.

In Eq.~(\ref{eq:Vrho_rhoV}), when $V(\tau)$ is multiplied to the left (or right) side of ${\rm e}^{-{\rm i}H_0 \tau}\rho_{\rm th}^{\rm disp}(\phi_{\rm ir}){\rm e}^{{\rm i}H_0 \tau}$, the optical coherences $\ket{i}\bra{0}$ (or $\ket{0}\bra{i}$) are created, resulting in phases of the form ${\rm e}^{-{\rm i}\Omega_e(t-\tau)}$ (or ${\rm e}^{{\rm i}\Omega_e(t-\tau)}$) with $\Omega_e$ denoting the overall scale of the energy gaps between the electronic ground and excited states. On the other hand, as shown in Eq.~(\ref{eq:light_matter_interaction_term}), $V(\tau)$ carries $\tau$-dependent phase factors ${\rm e}^{\pm{\rm i}\Omega_v \tau\mp{\rm i}{\bf k}_v \cdot {\bf r}}$. This implies that the rapid oscillations in $\tau$ are canceled when ${\rm e}^{-{\rm i}\Omega_v \tau+{\rm i}{\bf k}_v \cdot {\bf r}}$ from $V(\tau)$ is multiplied with the time evolution of $V(\tau){\rm e}^{-{\rm i}H_0 \tau}\rho_{\rm th}^{\rm disp}(\phi_{\rm ir}){\rm e}^{{\rm i}H_0 \tau}$, while the other phase factor ${\rm e}^{{\rm i}\Omega_v \tau-{\rm i}{\bf k}_v \cdot {\bf r}}$ from $V(\tau)$ leads to fast oscillations, which can be neglected upon integration over $\tau$ in Eq.~(\ref{eq:Vrho_rhoV}) (i.e., the rotating wave approximation). Similarly, the rapid oscillations in $\tau$ in the time evolution of ${\rm e}^{-{\rm i}H_0 \tau}\rho_{\rm th}^{\rm disp}(\phi_{\rm ir}){\rm e}^{{\rm i}H_0 \tau}V(\tau)$ are canceled by ${\rm e}^{{\rm i}\Omega_v \tau-{\rm i}{\bf k}_v \cdot {\bf r}}$. Therefore, when considering the spatial coherence ${\rm e}^{{\rm i}{\bf k}_v\cdot{\bf r}}$ imprinted on molecules over positions ${\bf r}$, it is sufficient to consider the first case,
\begin{align}
    \rho_{+{\bf k}_v}^{(1)}(t)
    &\approx {\rm i}{\rm e}^{{\rm i}{\bf k}_v\cdot {\bf r}} \int_{0}^{t}d\tau {\rm e}^{-{\rm i}H_0 (t-\tau)} A_v(\tau)(\boldsymbol{\mu}_+ \cdot{\bf e}_v){\rm e}^{-{\rm i}\Omega_v \tau}({\rm e}^{-{\rm i}H_0 \tau}\rho_{\rm th}^{\rm disp}(\phi_{\rm ir}){\rm e}^{{\rm i}H_0 \tau}){\rm e}^{{\rm i} H_0 (t-\tau)},\label{eq:visible_phase_matching}
\end{align}
where the transition dipole moment operators $\boldsymbol{\mu}_{\pm}$ are defined as
\begin{align}
    \boldsymbol{\mu}_+ &= \sum_{i=1}^{N}\boldsymbol{\mu}_{i} \ket{i}\bra{0},\\
    \boldsymbol{\mu}_- &= \sum_{i=1}^{N}\boldsymbol{\mu}_{i} \ket{0}\bra{i}.
\end{align}
In the impulsive limit, where the frequency spectrum of the visible pulse is sufficiently broad so that the pulse envelope function can be approximated by a Dirac delta function, i.e., $A_{v}(\tau)=\delta(\tau)$, Eq.~(\ref{eq:visible_phase_matching}) is reduced to
\begin{align}
    \rho_{+{\bf k}_v}^{(1)}(t)
    &\approx {\rm i}{\rm e}^{{\rm i}{\bf k}_v\cdot {\bf r}} {\rm e}^{-{\rm i}H_0 t} (\boldsymbol{\mu}_+ \cdot{\bf e}_v)\rho_{\rm th}^{\rm disp}(\phi_{\rm ir}){\rm e}^{{\rm i}H_0 t}.\label{eq:visible_phase_matching_impulsive}
\end{align}
These results show how to compute the linear response of a molecular ensemble with spatial coherence ${\rm e}^{{\rm i}{\bf k}_v\cdot{\bf r}}$ using a perturbative treatment of the light-matter interaction induced by the visible pulse.

We now consider the spatial coherence of the molecular ensemble induced by the IR pulse. In both Eqs.~(\ref{eq:visible_phase_matching}) and (\ref{eq:visible_phase_matching_impulsive}), the phase information associated with the IR pulse is encoded in the $\phi_{\rm ir}$-dependence of $\rho_{\rm th}^{\rm disp}(\phi_{\rm ir})$, where $\phi_{\rm ir}={\bf k}_{\rm ir}\cdot {\bf r}$. To make the $\phi_{\rm ir}$-dependence of $\rho_{+{\bf k}_v}^{(1)}(t)$ explicit, we now denote it as $\rho_{+{\bf k}_v}^{(1)}(t;
\phi_{\rm ir})$. Since $\rho_{\rm th}^{\rm disp}(\phi_{\rm ir})$ is $2\pi$-periodic in $\phi_{\rm ir}$ (see Eqs.~(\ref{eq:rho_th_disp})-(\ref{eq:beta_gaussian_pulse})), $\rho_{+{\bf k}_v}^{(1)}(t;\phi_{\rm ir})$ can be expressed as
\begin{align}
    \rho_{+{\bf k}_v}^{(1)}(t;\phi_{\rm ir})=\sum_{n\in \mathbb{Z}}{\rm e}^{{\rm i}n\phi_{\rm ir}} \rho_{+{\bf k}_v}^{(1,n)}(t)=\sum_{n\in \mathbb{Z}}{\rm e}^{{\rm i}n{\bf k}_{\rm ir}\cdot {\bf r}} \rho_{+{\bf k}_v}^{(1,n)}(t),
\end{align}
where $n$ runs over all integers. This implies that $\rho_{+{\bf k}_v}^{(1,n)}(t)$ describes the $n$-th Fourier component of $\rho_{+{\bf k}_v}^{(1)}(t;\phi_{\rm ir})$, characterized by the spatial coherence ${\rm e}^{{\rm i}n{\bf k}_{\rm ir}\cdot {\bf r}}$, which can be obtained by
\begin{align}
    \rho_{+{\bf k}_v}^{(1,n)}(t)=(2\pi)^{-1}\int_{0}^{2\pi}d\phi_{\rm ir} \,{\rm e}^{-{\rm i}n\phi_{\rm ir}}\rho_{+{\bf k}_v}^{(1)}(t;\phi_{\rm ir}).\label{eq:SM_phi_FT}
\end{align}
Combined with the spatial phase ${\rm e}^{{\rm i}{\bf k}_{v}\cdot {\bf r}}$ imprinted on the molecular ensemble by the visible pulse in Eq.~(\ref{eq:visible_phase_matching}) or (\ref{eq:visible_phase_matching_impulsive}), $\rho_{+{\bf k}_v}^{(1,n)}(t)$ gives rise to a spatial coherence of the form ${\rm e}^{{\rm i}({\bf k}_v+n{\bf k}_{\rm ir}) \cdot {\bf r}}$, which acts as the source of an electric field radiated by the molecular ensemble in the phase-matching direction ${\bf k}_{v} + n{\bf k}_{\rm ir}$.

The induced polarization ${\bf P}({\bf r},t)$, which enters Eq.~(\ref{eq:eom_for_classical_field}) as a source of the electric fields, can be obtained from the expectation value of the transition dipole moment operator
\begin{align}
    \langle \boldsymbol{\mu} (t)\rangle &= {\rm Tr}[\boldsymbol{\mu}\rho_{+{\bf k}_v}^{(1)}(t;\phi_{\rm ir})] \approx {\rm i}{\rm e}^{{\rm i}{\bf k}_v\cdot {\bf r}} {\rm Tr}[\boldsymbol{\mu}_{-} {\rm e}^{-{\rm i}H_0 t} (\boldsymbol{\mu}_+ \cdot{\bf e}_v)\rho_{\rm th}^{\rm disp}(\phi_{\rm ir}){\rm e}^{{\rm i}H_0 t}],
\end{align}
where we consider $\rho_{+{\bf k}_v}^{(1)}(t;\phi_{\rm ir})$ in the impulsive limit, which should be multiplied by ${\rm e}^{-{\rm i}n\phi_{\rm ir}}$ and then integrated with respect to $\phi_{\rm ir}$ from 0 to $2\pi$ to find a specific component propagating in a specific phase-matching direction ${\bf k}_v+n{\bf k}_{\rm ir}$ (see Eq.~(\ref{eq:SM_phi_FT})).

For isotropic samples, $\langle \boldsymbol{\mu}(t) \rangle$ should be averaged over random molecular orientations. This can be achieved by averaging it over randomly rotated dipole moments $\boldsymbol{\mu}_{ik}^{(g)}$ and $\boldsymbol{\mu}_{i}$, i.e.,\begin{align}
    \langle \boldsymbol{\mu} (t)\rangle_{\rm iso}=\int dR\,{\rm i}{\rm e}^{{\rm i}{\bf k}_v\cdot {\bf r}} {\rm Tr}[(R\boldsymbol{\mu}_{-}) {\rm e}^{-{\rm i}H_0 t} ((R\boldsymbol{\mu}_+) \cdot{\bf e}_v)\rho_{\rm th}^{\rm disp}(\phi_{\rm ir};(R\boldsymbol{\mu}_{ik}^{(g)})\cdot {\bf e}_{\rm ir}){\rm e}^{{\rm i}H_0 t}],
\end{align}
where $R$ denotes a rotation matrix, and $\rho_{\rm th}^{\rm disp}(\phi_{\rm ir})=\rho_{\rm th}^{\rm disp}(\phi_{\rm ir};(R\boldsymbol{\mu}_{ik}^{(g)})\cdot {\bf e}_{\rm ir})$ highlights that the state after the IR excitation depends on the molecular orientation via $\beta_{ik}$ (see Eqs.~(\ref{eq:rho_th_disp})-(\ref{eq:beta_gaussian_pulse})). For ${\bf e}_v={\bf e}_{\rm ir}={\bf e}_{z}$, the $x$ component of $\langle \boldsymbol{\mu}(t) \rangle_{\rm iso}$ is given by
\begin{align}
    \langle \boldsymbol{\mu}(t)\cdot{\bf e}_x \rangle_{\rm iso}&=\int dR\,{\rm i}{\rm e}^{{\rm i}{\bf k}_v\cdot {\bf r}} {\rm Tr}[(\boldsymbol{\mu}_{-}\cdot(R^\dagger {\bf e}_x)) {\rm e}^{-{\rm i}H_0 t} (\boldsymbol{\mu}_+ \cdot (R^\dagger {\bf e}_v))\rho_{\rm th}^{\rm disp}(\phi_{\rm ir};\boldsymbol{\mu}_{ik}^{(g)}\cdot (R^\dagger {\bf e}_{\rm ir})){\rm e}^{{\rm i}H_0 t}]\\
    &=\int\int\int d\phi d\theta d\phi'\frac{\sin(\theta)}{8\pi^2}\,{\rm i}{\rm e}^{{\rm i}{\bf k}_v\cdot {\bf r}} {\rm Tr}[(\boldsymbol{\mu}_{-}\cdot(R^\dagger {\bf e}_x)) {\rm e}^{-{\rm i}H_0 t} (\boldsymbol{\mu}_+ \cdot (R^\dagger {\bf e}_z))\rho_{\rm th}^{\rm disp}(\phi_{\rm ir};\boldsymbol{\mu}_{ik}^{(g)}\cdot (R^\dagger {\bf e}_{z})){\rm e}^{{\rm i}H_0 t}],
\end{align}
where the rotation matrix acts on ${\bf e}_x$ and ${\bf e}_z$ instead of the dipole moments $\boldsymbol{\mu}_{ik}^{(g)}$ and $\boldsymbol{\mu}_{i}$, and $R^\dagger$ is defined as
\begin{align}
    R^\dagger=R_z(\phi)R_y(\theta)R_z(\phi'),
\end{align}
where $R_y$ and $R_z$ are rotation matrices about the $y$ and $z$ axes, respectively, and $\phi,\phi'\in [0,2\pi]$ and $\theta\in [0,\pi]$. It can be shown that
\begin{align}
    R^\dagger {\bf e}_x &= (c(\theta)c(\phi)c(\phi')-s(\phi)s(\phi')){\bf e}_x + (c(\theta)s(\phi)c(\phi')+c(\phi)s(\phi')){\bf e}_y - s(\theta)c(\phi'){\bf e}_z,\\
    R^\dagger {\bf e}_y &= -(c(\theta)c(\phi)s(\phi')+s(\phi)c(\phi')){\bf e}_x - (c(\theta)s(\phi)s(\phi')-c(\phi)c(\phi')){\bf e}_y + s(\theta)s(\phi'){\bf e}_z,\\
    R^\dagger {\bf e}_z &= s(\theta)c(\phi){\bf e}_x+s(\theta)s(\phi){\bf e}_y+c(\theta){\bf e}_z,
\end{align}
where $c(\theta)=\cos(\theta)$, $s(\theta)=\sin(\theta)$, $c(\phi)=\cos(\phi)$, $s(\phi)=\sin(\phi)$, $c(\phi')=\cos(\phi')$, and $s(\phi')=\sin(\phi')$. Since $R^\dagger {\bf e}_z$ is independent of $\phi'$, whereas $R^\dagger {\bf e}_x$ contains terms proportional to $\cos(\phi')$ and $\sin(\phi')$, averaging over an isotropic distribution in $\phi'$ gives $\langle \boldsymbol{\mu}(t)\cdot{\bf e}_x \rangle_{\rm iso}=0$. Similarly, one can show that $\langle \boldsymbol{\mu}(t)\cdot{\bf e}_y \rangle_{\rm iso}=0$. Therefore, for isotropic samples, the expectation value of the transition dipole moment $\langle \boldsymbol{\mu}(t) \rangle$ is polarized along the $z$-axis, i.e., parallel to the polarization direction of the visible and IR pulses (${\bf e}_{\rm ir}={\bf e}_{v}={\bf e}_z$).

In this work, we compute the Fourier transform of the dipole-dipole correlation function
\begin{align}
    \langle \boldsymbol{\mu} (t)\cdot{\bf e}_z\rangle_{\rm iso} &= \int dR\,{\rm i}{\rm e}^{{\rm i}{\bf k}_v\cdot {\bf r}} {\rm Tr}[(\boldsymbol{\mu}_{-}\cdot(R^\dagger {\bf e}_z)) {\rm e}^{-{\rm i}H_0 t} (\boldsymbol{\mu}_+ \cdot (R^\dagger {\bf e}_z))\rho_{\rm th}^{\rm disp}(\phi_{\rm ir};\boldsymbol{\mu}_{ik}^{(g)}\cdot (R^\dagger {\bf e}_{z})){\rm e}^{{\rm i}H_0 t}],\label{eq:dipole_dipole_corr_iso}
\end{align}
leading to the spectrum $S(\omega;\phi_{\rm ir})$ originating from a sub-ensemble characterized by a specific $\phi_{\rm ir}$. These $\phi_{\rm ir}$-dependent spectra $S(\omega;\phi_{\rm ir})$ are related to the spectra $S_n(\omega)$ measured under the phase-matching conditions ${\bf k}_{v}+n{\bf k}_{\rm ir}$ by Fourier transformation:
\begin{align}
    S_n(\omega)&=(2\pi)^{-1}\int_{0}^{2\pi}d\phi_{\rm ir} \,{\rm e}^{-{\rm i}n\phi_{\rm ir}}S(\omega;\phi_{\rm ir}),\\
    S(\omega;\phi_{\rm ir})&=\sum_{n\in \mathbb{Z}}{\rm e}^{{\rm i}n\phi_{\rm ir}}S_{n}(\omega).
\end{align}
We note that for the isotropic samples measured using the IR and visible pulses with parallel polarizations (${\bf e}_{\rm ir}={\bf e}_{v}={\bf e}_z$), the $S_n(\omega)$ spectra vanish for every odd $n$. In Eq.~(\ref{eq:dipole_dipole_corr_iso}), the dipole-dipole correlation function is averaged over the random orientations of ${\bf u}=R^\dagger {\bf e}_z$. Under the transformation ${\bf u}\rightarrow -{\bf u}$, the transition dipole moment operators change sign, i.e., $\boldsymbol{\mu}_{-}\cdot {\bf u}\rightarrow -\boldsymbol{\mu}_{-}\cdot {\bf u}$ and $\boldsymbol{\mu}_{+}\cdot {\bf u}\rightarrow -\boldsymbol{\mu}_{+}\cdot {\bf u}$, but these two sign changes cancel each other in Eq.~(\ref{eq:dipole_dipole_corr_iso}). This transformation also changes the vibrational state after the IR excitation, $\rho_{\rm th}^{\rm disp}(\phi_{\rm ir};\boldsymbol{\mu}_{ik}^{(g)}\cdot {\bf u})\rightarrow \rho_{\rm th}^{\rm disp}(\phi_{\rm ir};-\boldsymbol{\mu}_{ik}^{(g)}\cdot {\bf u})$. Importantly, the effects of the IR pulse are fully described by the effective electronic Hamiltonian in Eq.~(\ref{eqSM:effective_H_e}), in which the transformation ${\bf u}\rightarrow -{\bf u}$ changes the sign of the IR-induced displacement amplitudes, $\beta_{ik}\rightarrow -\beta_{ik}$. This sign change can be compensated for by a $\pi$-phase shift of the IR pulse, i.e., $\phi_{\rm ir}\rightarrow \phi_{\rm ir}+\pi$ in Eq.~(\ref{eq:beta_ik_Gaussian_SM}). Consequently, the orientationally averaged spectra satisfy $S(\omega;\phi_{\rm ir})=S(\omega;\phi_{\rm ir}+\pi)$. Since the $S_n(\omega)$ spectra are obtained from the Fourier transform of $S(\omega;\phi_{\rm ir})$ with respect to $\phi_{\rm ir}$ over $[0,2\pi]$, the $\pi$-periodicity of $S(\omega;\phi_{\rm ir})$ ensures that $S_n(\omega)$ vanish for every odd $n$.

\section{Model parameters}

In this work, we consider a dimer consisting of two pigments ($N=2$), each modeled as a two-level electronic system. The detuning in the mean site energies is taken to be $\langle \epsilon_1- \epsilon_2\rangle$ = 0, and the electronic coupling is taken to be $100\,{\rm cm}^{-1}\lesssim |V_{12}| \lesssim 600\,\mathrm{cm}^{-1}$, corresponding to typical values in PPCs~\cite{SM_AdolphsNJ2006,SM_CaycedoNC2022}. In the main text and Sec.~V A of the SM, correlated Gaussian static disorder is considered, defined by $\epsilon_1=\epsilon_2$, with a mean of $\langle \epsilon_1\rangle = \langle\epsilon_2\rangle = 12500\,{\rm cm}^{-1}$ and a standard deviation of $80\,{\rm cm}^{-1}$. In Sec.~V B of the SM, uncorrelated Gaussian static disorder in the site energies is considered with a mean of $\langle \epsilon_1\rangle = \langle\epsilon_2\rangle = 12500\,{\rm cm}^{-1}$ and a standard deviation of $80\,{\rm cm}^{-1}$, typical for PPCs~\cite{SM_CaycedoNC2022}. As shown in Sec.~V, the correlated and uncorrelated static disorder models lead to qualitatively similar $S(\omega;\phi_{\rm ir})$ spectra, while the correlated disorder model requires less computational resources and simplifies the analysis of simulation results.

The angle between the transition dipole moments $\boldsymbol{\mu}_{1}$ and $\boldsymbol{\mu}_{2}$ of the two pigments is taken to be approximately $90^{\circ}$, similar to that between sites 1 and 2 of the FMO complex. Specifically, we assume $\boldsymbol{\mu}_{1}=(-7.9112, -3.8307, 0.0013)$ Debye and $\boldsymbol{\mu}_{2}=R_z(\pi/2)\boldsymbol{\mu}_{1}=(3.8307, -7.9112, 0.0013)$ Debye, where $R_z(\pi/2)$ denotes a rotation matrix about the $z$-axis by $90^{\circ}$.

For simplicity, we consider identical local vibrational environments (i.e., $g_{k}=g_{ik}$ for all $i$). We consider 116 intra-pigment vibrational modes of the BChl{\it a} pigment in the gas phase, computed using first-principles methods (DFT/TDDFT with CAM-B3LYP/6-31+G** basis set). These modes are characterized by their vibrational frequencies $\omega_k$, Huang-Rhys factors $s_{k}=(g_{k}/\omega_k)^2$, and the dynamic components $\mathbf{\mu}_{ik}^{(g)}$ of the ground-state dipole moment, defined with respect to the transition dipole moment $\boldsymbol{\mu}_{i}=(-7.9112, -3.8307, 0.0013)$ Debye between the electronic ground state and the first excited ($Q_y$) state. The corresponding parameter values can be found in the supplemental data file: parameters.txt.

To take into account the relaxation of the intra-pigment vibrational modes on a picosecond time scale~\cite{SM_TamascelliPRL2018,SM_SomozaPRL2019}, each intra-pigment mode is modeled by an independent set of harmonic oscillators with the corresponding vibronic coupling $g_{k}=\omega_{k}\sqrt{s_{k}}$ distributed over the oscillators. Specifically, each intra-pigment mode is modeled by a Lorentzian spectral density to conserve the reorganization energy $\lambda=\sum_{k=1}^{116}\omega_k s_{k}=\sum_{k=1}^{116}\int_{0}^{\infty}d\omega J_{L,k}(\omega)/\omega$, where
\begin{align}
    J_{L,k}(\omega) = \frac{4 \omega_k s_{k} \gamma_k (\omega_k^2+\gamma_k^2)}{\pi}\frac{\omega}{((\omega+\omega_k)^2+\gamma_k^2)((\omega-\omega_k)^2+\gamma_k^2)},
\end{align}
with vibrational relaxation rates $\gamma_k=(1\,{\rm ps})^{-1}\approx 5.3\,{\rm cm}^{-1}$, and vibrational frequencies $\omega_k$ and Huang-Rhys factors $s_k$ summarized in the supplemental data file: parameters.txt. In addition, we include protein modes modeled by the Adolphs-Renger phonon spectral density, with parameters taken from those used for the Fenna-Matthews-Olson (FMO) photosynthetic complex,
\begin{align}
    J_{\rm AR}(\omega) = \frac{S_0}{S_1+S_2}\sum_{i=1}^{2}\frac{S_i}{7! 2 \Omega_i^4}\omega^5 {\rm e}^{-(\omega/\Omega_i)^{1/2}},
\end{align}
with $S_0=0.29$, $S_1=0.8$, $S_2=0.5$, $\Omega_1=0.069\,{\rm meV}$, and $\Omega_2=0.24\,{\rm meV}$~\cite{SM_RatsepJL2007,SM_LorenzoniSciAdv2025}. The total phonon spectral density is therefore given by $J(\omega)=J_{\rm AR}(\omega)+\sum_{k=1}^{116}J_{L,k}(\omega)$, as shown in Fig.~\ref{figS2}(a). In the simulations, we consider $T=77\,{\rm K}$, and the simulation parameters entering nonperturbative HEOM~\cite{SM_CaycedoNC2022} and DAMPF~\cite{SM_SomozaPRL2019} methods are determined by a multi-exponential fitting of the two-time correlation function~\cite{SM_LorenzoniPRL2024}, defined 
\begin{align}
    C(t)=\int_{0}^{\infty} d\omega J(\omega)({\rm coth}(\omega/2k_B T)\cos(\omega t)-{\rm i} \sin(\omega t)).
\end{align}
In HEOM simulations, the two-time correlation function is fitted by 13 exponentials, and a hierarchy depth of 9 is used for the hierarchical structure of auxiliary operators~\cite{SM_CaycedoNC2022}. The quality of the fit is shown in Fig.~\ref{figS2}(b), which is sufficiently accurate to reproduce the analytical solution for the monomer absorption spectrum ($N=1$) in the absence of the IR pulse~\cite{SM_CaycedoNC2022}, as shown in Fig.~\ref{figS2}(c). In DAMPF simulations, 35 pseudomodes are considered to describe the two-time correlation function~\cite{SM_LorenzoniPRL2024}, yielding a fit quality comparable to that shown in Fig.~\ref{figS2}(b). A local dimension of 12 is used for the four lowest-frequency pseudomodes, while a local dimension of 6 is used for the remaining higher-frequency pseudomodes. The bond dimension is set to 25. The HEOM and DAMPF parameters obtained from the fitting are summarized in the supplemental data file: parameters.txt.

\begin{figure*}
    \includegraphics[width=1.0\linewidth]{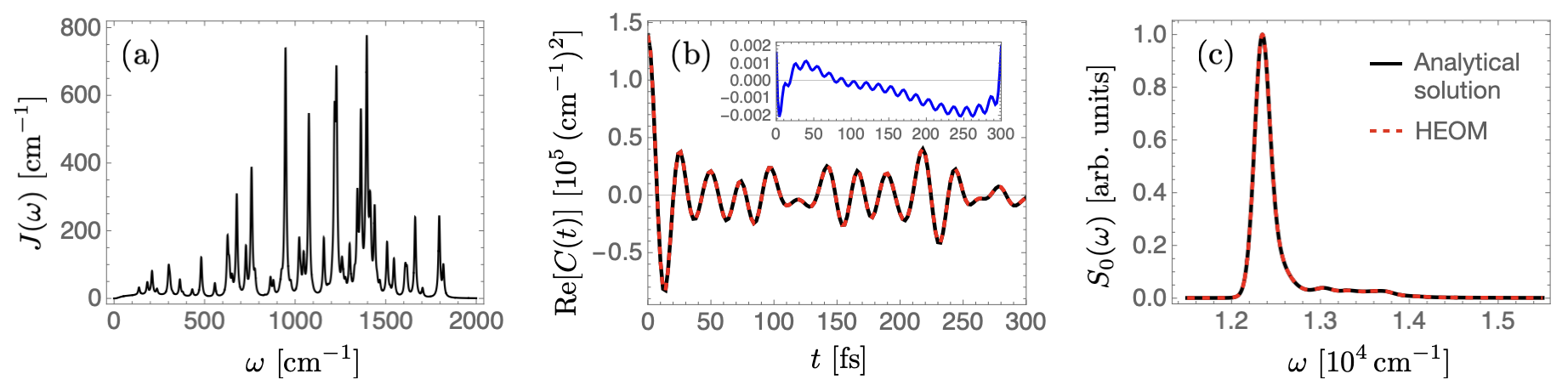}
    \caption{(a) Phonon spectral density $J(\omega)$ consisting of the AR spectral density and 116 Lorentzian spectral densities. (b) Real part of the two-time correlation function $C(t)$ corresponding to the phonon spectral density in (a) at $T=77\,{\rm K}$, shown in black, together with its multi-exponential fit in red, using 13 exponentials for the HEOM simulations~\cite{SM_CaycedoNC2022}. The fitting error is shown in blue and is three orders of magnitude smaller than the maximum amplitude of the two-time correlation function. (c) Monomer absorption spectra $S_0(\omega)$ in the absence of IR excitation ($N=1$, $\langle \epsilon_1\rangle=12500\,{\rm cm}^{-1}$). The analytical solution is shown in black, and the numerical HEOM results obtained using the fitting parameters from (b) are shown in red~\cite{SM_CaycedoNC2022}. We note that, in the presence of Gaussian static disorder with a standard deviation of $80\,{\rm cm}^{-1}$, ensemble-averaged optical coherences decay within $300\,{\rm fs}$ (i.e., the time window considered in (b)), whose Fourier transform yields the monomer absorption spectra shown in (c).}
    \label{figS2}
\end{figure*}

Similar to the vibronic couplings, $g_k^2\rightarrow J_{L,k}(\omega)$, we introduce a continuous function of the IR-induced displacement, $\beta_{ik}\rightarrow \beta_{ik}(\omega)$, for each intra-pigment vibrational mode ${ik}$ to account for the vibrational relaxation during the IR excitation, defined as
\begin{align}
    \beta_{ik}(\omega) &= \sqrt{L_{k}(\omega)} \left(-{\rm i} \int_{t_0}^{0}dt' (\boldsymbol{\mu}_{ik}^{(g)}\cdot{\bf E}_{\rm ir}(t')){\rm e}^{{\rm i} \omega t'}\right),\\
    L_{k}(\omega) &= \frac{4 \gamma_k (\omega_k^2+\gamma_k^2)}{\pi}\frac{1}{((\omega+\omega_k)^2+\gamma_k^2)((\omega-\omega_k)^2+\gamma_k^2)},
\end{align}
where the Lorentzian function satisfies $\int_{0}^{\infty}d\omega L_{k}(\omega)=1$. For the Gaussian pulse in Eq.~(\ref{eq:gaussian_pulse}), satisfying $\sigma_{\rm ir}^2\omega_k\Omega_{\rm ir}\gg 1$, $\beta_{ik}(\omega)$ reduces to
\begin{align}
    \beta_{ik}(\omega)\approx \sqrt{L_{k}(\omega)}\left(-{\rm i}(\boldsymbol{\mu}_{ik}^{(g)}\cdot{\bf e}_{\rm ir})\sqrt{\frac{\pi}{2}}A_{\rm ir}\sigma_{\rm ir}{\rm e}^{-{\rm i}3\sigma_{\rm ir}\omega}{\rm e}^{i\phi_{\rm ir}}{\rm e}^{-\sigma_{\rm ir}^2(\omega-\Omega_{\rm ir})^{2}/2}\right).
\end{align}
In this work, we investigate how the IR excitation of high-frequency (or low-frequency) intra-pigment vibrational modes, which are off-resonant with the excitonic splitting $\Delta=\sqrt{(\epsilon_1-\epsilon_2)^2+4 V_{12}^2}$ in the range of $200\text{--}500\,{\rm cm}^{-1}$ (or $1200\,{\rm cm}^{-1}$), affects excitonic dynamics and optical responses by tuning the IR frequency spectrum. We assume that the IR excitation of the low-frequency protein modes described by the AR spectral density is negligible.

The mean phonon number induced by the IR pulse, $\langle \delta n_{\rm ir}\rangle\equiv{\rm Tr}[n(D^\dagger \rho_{\rm th}(T)D-\rho_{\rm th}(T))]=\sum_{i,k}|\beta_{ik}|^2$ with $n=\sum_{i,k}b_{ik}^\dagger b_{ik}$, is given by
\begin{align}
    \langle \delta n_{\rm ir}\rangle = \sum_{i,k} \int_{0}^{\infty} d\omega |\beta_{ik}(\omega)|^2 = \sum_{i,k} \int_{0}^{\infty} d\omega L_{k}(\omega) \left|-{\rm i} \int_{t_0}^{0}dt' (\boldsymbol{\mu}_{ik}^{(g)}\cdot{\bf E}_{\rm ir}(t')){\rm e}^{{\rm i} \omega t'}\right|^2.\label{eq:mean_phonon_number}
\end{align}
When the spectrum of the IR pulse is broad enough that the integral in the last term of Eq.~(\ref{eq:mean_phonon_number}) is nearly independent of $\omega$, the mean phonon number reduces to that of the discrete vibrational modes, i.e., $\sum_{i,k} \int_{0}^{\infty} d\omega |\beta_{ik}(\omega)|^2\approx \sum_{i,k}|\beta_{ik}|^2$ with $\beta_{ik}$ defined as in Eq.~(\ref{eq:beta_ik_discrete}). This condition is satisfied when the widths $\gamma_k$ of the Lorentzian functions $L_k(\omega)$ are sufficiently narrow, such that the vibrational relaxation on the time scales $\gamma_k^{-1}$ is negligible over the pulse duration of the IR pulse (see Eq.~(\ref{eq:beta_gaussian_pulse})). For the Gaussian pulse in Eq.~(\ref{eq:gaussian_pulse}), satisfying $\sigma_{\rm ir}^2\omega_k\Omega_{\rm ir}\gg 1$, $\langle \delta n_{\rm ir}\rangle$ reduces to
\begin{align}
    \langle \delta n_{\rm ir}\rangle = \sum_{i,k} \int_{0}^{\infty} d\omega L_{k}(\omega) (\boldsymbol{\mu}_{ik}^{(g)}\cdot{\bf e}_{\rm ir})^2\frac{\pi}{2}A_{\rm ir}^2\sigma_{\rm ir}^2{\rm e}^{-\sigma_{\rm ir}^2(\omega-\Omega_{\rm ir})^{2}}.
\end{align}
For isotropic samples, it further simplifies to
\begin{align}
    \langle \delta n_{\rm ir}\rangle_{\rm iso} = \sum_{i,k} \int_{0}^{\infty} d\omega L_{k}(\omega) |\boldsymbol{\mu}_{ik}^{(g)}|^2\frac{\pi}{6}A_{\rm ir}^2\sigma_{\rm ir}^2{\rm e}^{-\sigma_{\rm ir}^2(\omega-\Omega_{\rm ir})^{2}}.\label{eq:mean_phonon_number_isotropic}
\end{align}
In this work, the intensity of the IR pulse is characterized by the maximum $\delta n_{\rm max}$ of the mean phonon numbers $\delta n_{ik}$ of individual intra-pigment modes induced by the IR pulse for isotropic samples, defined as
\begin{align}
    \delta n_{\rm max} &= \max_{i,k} \delta n_{ik},\\
    \delta n_{ik} &= \int_{0}^{\infty} d\omega L_{k}(\omega) |\boldsymbol{\mu}_{ik}^{(g)}|^2\frac{\pi}{6}A_{\rm ir}^2\sigma_{\rm ir}^2{\rm e}^{-\sigma_{\rm ir}^2(\omega-\Omega_{\rm ir})^{2}}.
\end{align}
As an example, in Fig.~\ref{figS3}, the IR-induced mean phonon numbers $\delta n_{ik}$ of individual intrapigment modes for $\delta n_{\rm max}=1$ are shown in blue, together with the squared magnitude of the dynamic component of the ground-state dipole moment $|\mu^{(g)}(\omega)|^2$ (red) and the frequency spectrum of the IR pulse (black) considered in Figs.~2(a), (c) and (d) of the main text. Finally, the effective electronic term $-\sum_{i=1}^{N}\ket{i}\bra{i}\sum_{k}g_{k}(\beta_{ik}{\rm e}^{-i\omega_k t}+\beta_{ik}^* {\rm e}^{i\omega_k t})$ induced by the IR pulse can be rewritten in terms of $J_{L,k}(\omega)$ and $\beta_{ik}(\omega)$ as
\begin{align}
    -\sum_{i=1}^{N}\ket{i}\bra{i} \left(\sum_{k=1}^{116}\int_{0}^{\infty}d\omega \sqrt{J_{L,k}(\omega)}(\beta_{ik}(\omega){\rm e}^{-i\omega t}+\beta_{ik}^*(\omega) {\rm e}^{i\omega t})\right).
\end{align}

\begin{figure*}
    \includegraphics[width=1.0\linewidth]{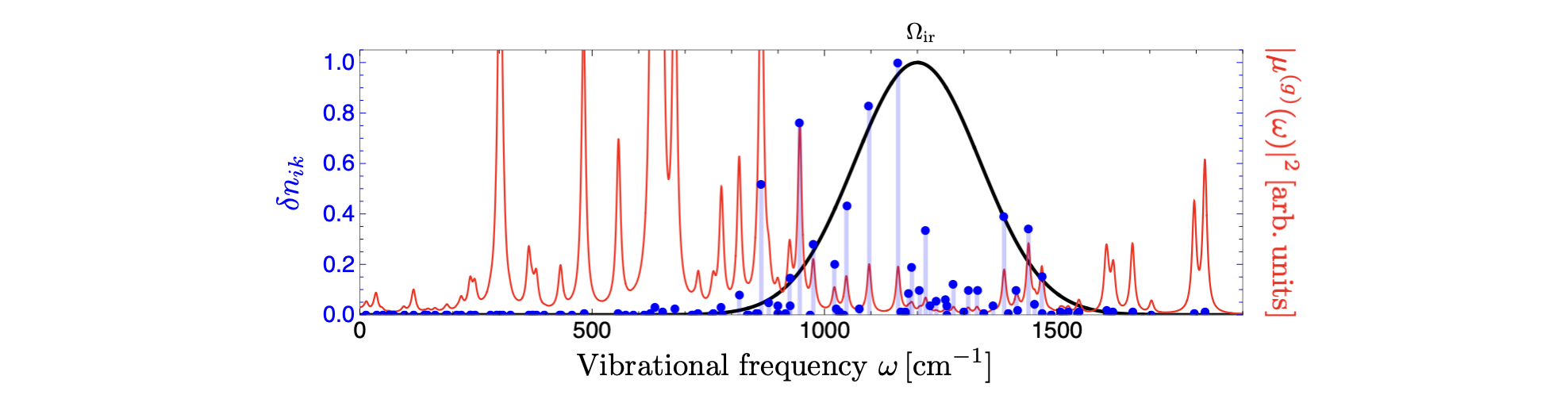}
    \caption{The IR-induced mean phonon numbers $\delta n_{ik}$ of the 116 intrapigment modes (i.e., $k\in \{1,2,\cdots,116\}$) for $\delta n_{\rm max}=1$ (blue), the squared magnitude of the dynamic component of the ground-state dipole moment $|\mu^{(g)}(\omega)|^2$ (red), and the frequency spectrum of the IR pulse (black) considered in Figs.~2(a), (c) and (d) of the main text.}
    \label{figS3}
\end{figure*}

\section{Additional Simulation Results}

\begin{figure*}
    \includegraphics[width=1.0\linewidth]{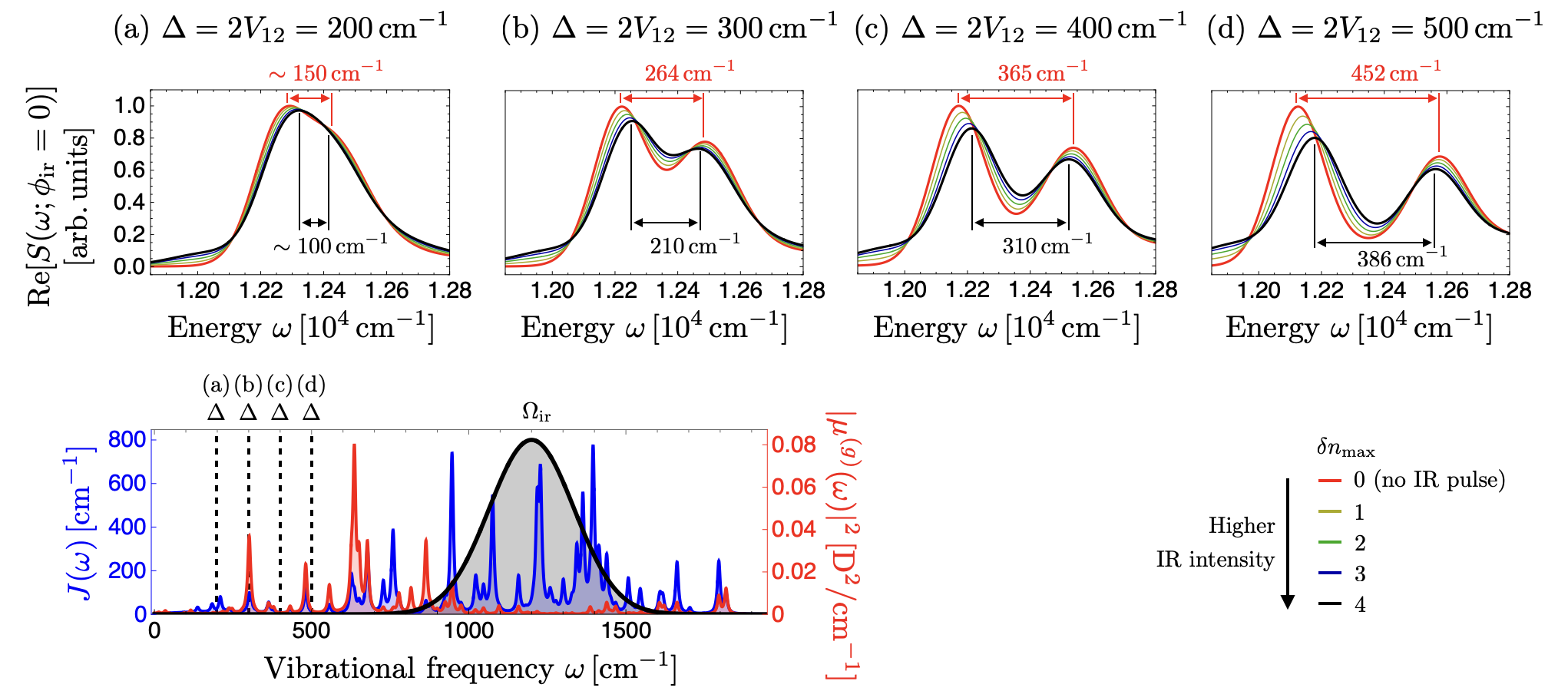}
    \caption{(a-d) $S(\omega;\phi_{\rm ir}=0)$ spectra for excitonic splittings $\Delta=2V_{12}\in\{200,300,400,500\}\,{\rm cm}^{-1}$. All other model parameters are the same as those used in Fig.~2(c) in the main text (i.e., correlated static disorder, $\Omega_{\rm ir}=1200\,{\rm cm}^{-1}$, $\sigma_{\rm ir}=2\pi\Omega_{\rm ir}^{-1}$, $\tau_{\rm ir}=-3\sigma_{\rm ir}$, $\delta n_{\rm max}\in\{0,1,2,3,4\}$, $I_{\rm peak}\approx \delta n_{\rm max} (8.3\times 10^{11})\,{\rm W/cm^2}$).}
    \label{figS4}
\end{figure*}

\begin{figure*}
    \includegraphics[width=1.0\linewidth]{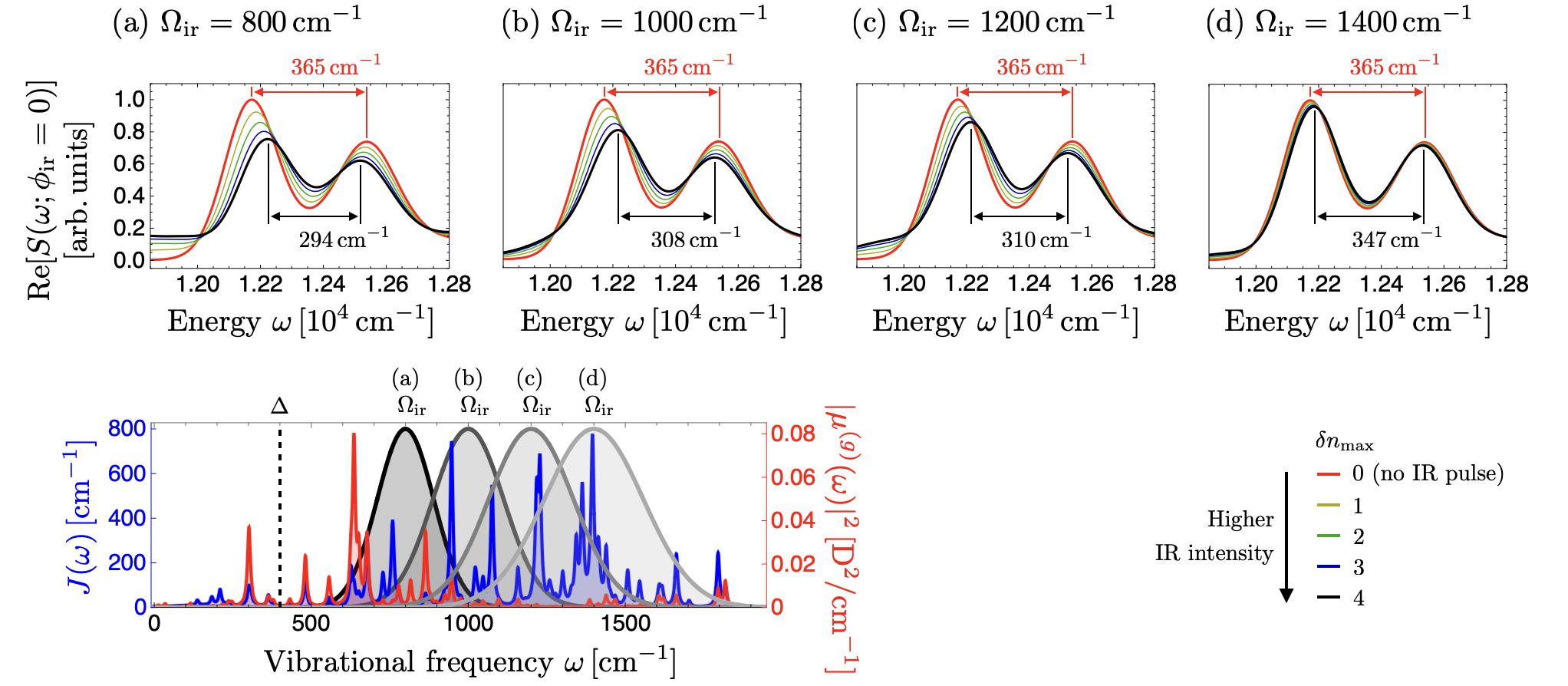}
    \caption{(a-d) $S(\omega;\phi_{\rm ir}=0)$ spectra for IR central frequencies $\Omega_{\rm ir}\in\{800,1000,1200,1400\}\,{\rm cm}^{-1}$, durations $\sigma_{\rm ir}=2\pi\Omega_{\rm ir}^{-1}$, and peak intensities $I_{\rm peak}\approx \delta n_{\rm max} \{9.1\times 10^{10},2.5\times 10^{11},8.3\times 10^{11},9.8\times 10^{11}\}\,{\rm W/cm^2}$. All other model parameters are the same as those used in Fig.~2(c) in the main text (i.e., correlated static disorder, $\Delta=2V_{12}=400\,{\rm cm}^{-1}$, $\tau_{\rm ir}=-3\sigma_{\rm ir}$, $\delta n_{\rm max}\in\{0,1,2,3,4\}$).}
    \label{figS5}
\end{figure*}

\begin{figure*}
    \includegraphics[width=1.0\linewidth]{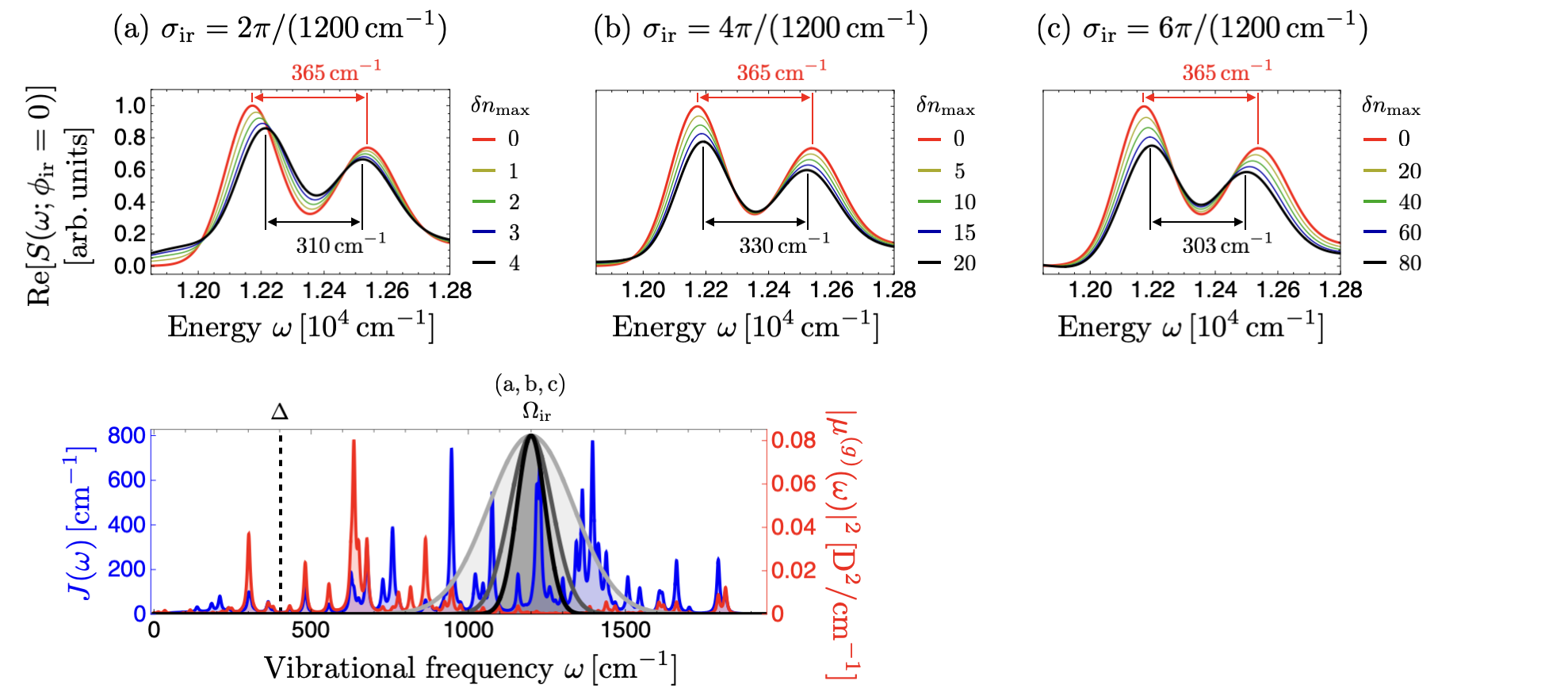}
    \caption{(a-c) $S(\omega;\phi_{\rm ir}=0)$ spectra for an IR central frequency $\Omega_{\rm ir}=1200\,{\rm cm}^{-1}$ with (a) duration $\sigma_{\rm ir}=2\pi\Omega_{\rm ir}^{-1}$, peak intensity $I_{\rm peak}\approx \delta n_{\rm max} (8.3\times 10^{11})\,{\rm W/cm^2}$, (b) $\sigma_{\rm ir}=4\pi\Omega_{\rm ir}^{-1}$, $I_{\rm peak}\approx \delta n_{\rm max} (5.8\times 10^{11})\,{\rm W/cm^2}$, and (c) $\sigma_{\rm ir}=6\pi\Omega_{\rm ir}^{-1}$, $I_{\rm peak}\approx \delta n_{\rm max} (3.8\times 10^{11})\,{\rm W/cm^2}$. In (a), $\delta n_{\rm max}=\{0,1,2,3,4\}$, as in Fig.~2(c) in the main text, whereas in (b) and (c), $\delta n_{\rm max}=\{0,5,10,15,20\}$ and $\delta n_{\rm max}=\{0,20,40,60,80\}$ are considered, respectively, to obtain energy-gap shifts comparable to those in (a).  All other model parameters are the same as those used in Fig.~2(c) in the main text (i.e., correlated static disorder, $\Delta=2V_{12}=400\,{\rm cm}^{-1}$, $\tau_{\rm ir}=-3\sigma_{\rm ir}$).}
    \label{figS6}
\end{figure*}

\begin{figure*}
    \includegraphics[width=1.0\linewidth]{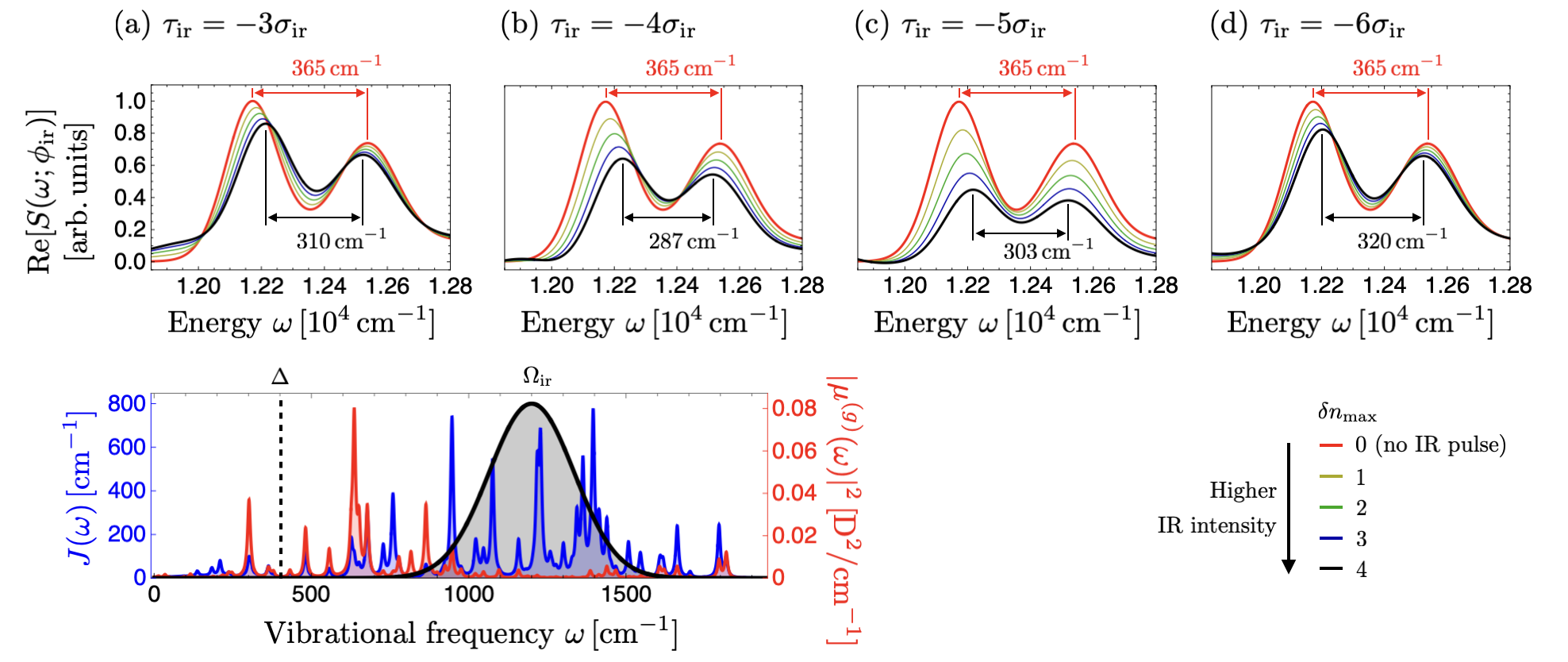}
    \caption{(a-d) $S(\omega;\phi_{\rm ir}=0)$ spectra for $\tau_{\rm ir}=-m\sigma_{\rm ir}$ with $m\in\{3,4,5,6\}$. All other model parameters are the same as those used in Fig.~2(c) in the main text (i.e., correlated static disorder, $\Delta=2V_{12}=400\,{\rm cm}^{-1}$, $\Omega_{\rm ir}=1200\,{\rm cm}^{-1}$, $\sigma_{\rm ir}=2\pi\Omega_{\rm ir}^{-1}$, $\delta n_{\rm max}\in\{0,1,2,3,4\}$, $I_{\rm peak}\approx \delta n_{\rm max} (8.3\times 10^{11})\,{\rm W/cm^2}$).}
    \label{figS7}
\end{figure*}

\begin{figure*}
    \includegraphics[width=1.0\linewidth]{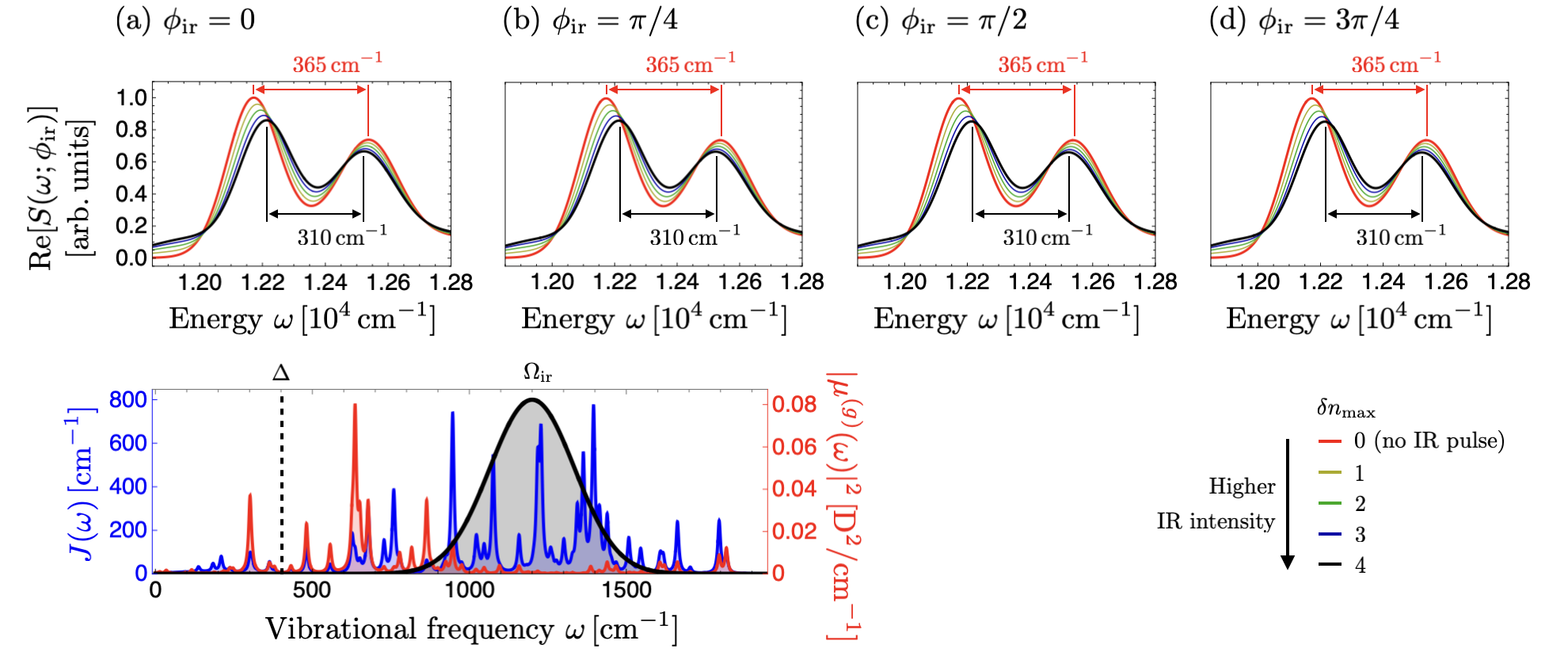}
    \caption{(a-d) $S(\omega;\phi_{\rm ir})$ spectra for $\phi_{\rm ir}\in\{0,\pi/4,\pi/2,3\pi/4\}$, which are nearly identical, with only minor differences in magnitude in the presence of the IR pulse (i.e., $\delta n_{\rm max}>0$). All other model parameters are the same as those used in Fig.~2(c) in the main text (i.e., correlated static disorder, $\Delta=2V_{12}=400\,{\rm cm}^{-1}$, $\Omega_{\rm ir}=1200\,{\rm cm}^{-1}$, $\sigma_{\rm ir}=2\pi\Omega_{\rm ir}^{-1}$, $\tau_{\rm ir}=-3\sigma_{\rm ir}$, $\delta n_{\rm max}\in\{0,1,2,3,4\}$, $I_{\rm peak}\approx \delta n_{\rm max} (8.3\times 10^{11})\,{\rm W/cm^2}$).}
    \label{figS8}
\end{figure*}

\begin{figure*}
    \includegraphics[width=1.0\linewidth]{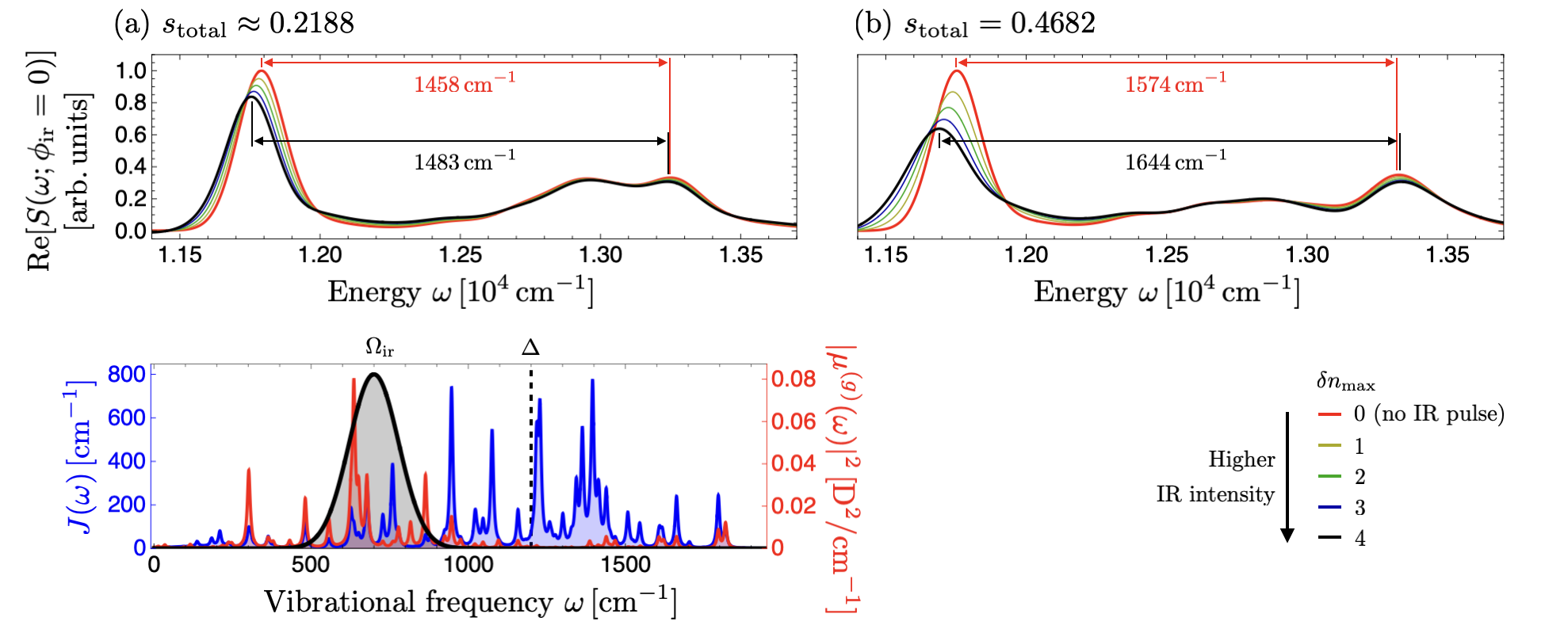}
    \caption{(a-b) $S(\omega;\phi_{\rm ir}=0)$ spectra for total Huang-Rhys factors of $\sim 0.2188$ (theoretical estimation) and $0.4682$ (rescaled to the experimental estimation) for the 116 intra-pigment vibrational modes obtained from first-principles calculations, as in Figs.~2(c) and (d) in the main text. All other model parameters are the same as those used in Fig.~2(e) in the main text (i.e., correlated static disorder, $\Delta=2V_{12}=1200\,{\rm cm}^{-1}$, $\Omega_{\rm ir}=700\,{\rm cm}^{-1}$, $\sigma_{\rm ir}=2\pi\Omega_{\rm ir}^{-1}$, $\tau_{\rm ir}=-3\sigma_{\rm ir}$, $\delta n_{\rm max}\in\{0,1,2,3,4\}$, $I_{\rm peak}\approx \delta n_{\rm max} (5.1\times 10^{10})\,{\rm W/cm^2}$).}
    \label{figS9}
\end{figure*}

\begin{figure*}
    \includegraphics[width=1.0\linewidth]{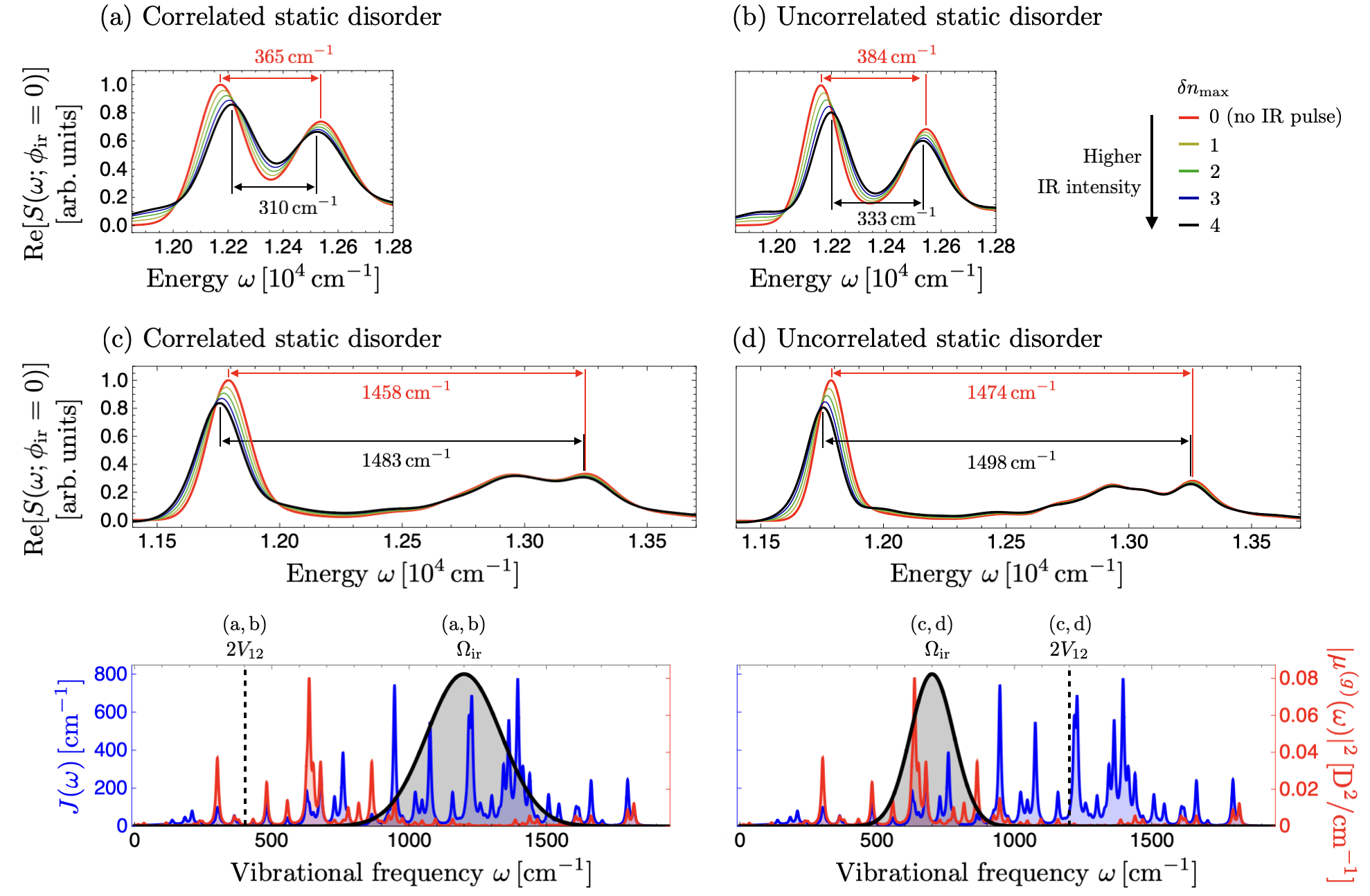}
    \caption{(a) $S(\omega;\phi_{\rm ir}=0)$ spectra with correlated static disorder, identical to those shown in Fig.~2(c) in the main text (i.e., $V_{12}=200\,{\rm cm}^{-1}$), and (b) the corresponding $S(\omega;\phi_{\rm ir}=0)$ spectra with uncorrelated static disorder. (c) $S(\omega;\phi_{\rm ir}=0)$ spectra with correlated static disorder, identical to those shown in Fig.~\ref{figS9}(a) (i.e., $V_{12}=600\,{\rm cm}^{-1}$, $\tau_{\rm ir}=-3\sigma_{\rm ir}$), and (d) the corresponding $S(\omega;\phi_{\rm ir}=0)$ spectra with uncorrelated static disorder.}
    \label{figS10}
\end{figure*}

\subsection{Correlated Static Disorder Model}

Here we provide additional simulation results obtained based on the correlated static disorder model (see Sec.~IV of the SM). The correlated static disorder leads to a Gaussian dephasing $\exp(-0.5\sigma_{\rm SD}^2t^2)$ of the optical coherence dynamics as a function of time $t$. For the standard deviation $\sigma_{\rm SD}=80\,{\rm cm}^{-1}$ considered in this work, the Gaussian dephasing ensures that ensemble-averaged optical coherences decay within $\sim 300\,{\rm fs}$. Since the detuning in site energies is fixed to $\epsilon_1-\epsilon_2=0$ across random realizations of the site energies, the optical coherence dynamics determining the $S(\omega;\phi_{\rm ir})$ spectra only need to be computed for a single case where the site energies are identical to their mean values, i.e., $\epsilon_1=\epsilon_2=12500\,{\rm cm}^{-1}$, and then multiplied by the Gaussian dephasing $\exp(-0.5\sigma_{\rm SD}^2t^2)$ to account for the effects of the correlated static disorder.

However, the ensemble average over molecular orientations (i.e., isotropic samples) requires repeated numerical simulations. In this work, the random molecular orientations are realized by using the spherical Fibonacci lattice consisting of a finite number $N_{\rm F}$ of unit vectors approximately uniformly distributed over the unit sphere. The unit vectors are defined as $(\sqrt{1-y_k^2}\cos(2\pi\eta k),y_k,\sqrt{1-y_k^2}\sin(2\pi\eta k))$ where $\eta=(\sqrt{5}-1)/2$, $y_k=1-(2k+1)/N_{F}$, and the integer-valued index $k\in\{0,1,2,\cdots,N_F-1\}$ labels the unit vectors. In simulations, it is found that $N_F\gtrsim 100$ is sufficient to obtain numerical convergence of the $S(\omega;\phi_{\rm ir})$ spectra.

In Fig.~\ref{figS4}, the $S(\omega;\phi_{\rm ir}=0)$ spectra are shown for excitonic splittings $\Delta=2 V_{12}\in\{200,300,400,500\}\,{\rm cm}^{-1}$ when relatively high-frequency intra-pigment vibrational modes are excited by an IR pulse ($\Omega_{\rm ir}=1200\,{\rm cm}^{-1}$, $\sigma_{\rm ir}=2\pi\Omega_{\rm ir}^{-1}$). For all the excitonic splittings, the energy gap between main absorption peaks is smaller than the excitonic splitting, when the IR pulse is absent, as shown in red. As the IR intensity increases, with $\delta n_{\rm max}\in\{1,2,3,4\}$, the energy gap between the main peaks in the $S(\omega;\phi_{\rm ir}=0)$ gradually decreases.

In Fig.~\ref{figS5}, the $S(\omega;\phi_{\rm ir}=0)$ spectra are shown for IR central frequencies $\Omega_{\rm ir}\in\{800,1000,1200,1400\}\,{\rm cm}^{-1}$ when the excitonic splitting is $\Delta=2 V_{12}=400\,{\rm cm}^{-1}$. The IR excitation of the relatively high-frequency intra-pigment vibrational modes reduces the energy gap between the main peaks in the $S(\omega;\phi_{\rm ir}=0)$ spectra, and the magnitude of this reduction decreases as the IR central frequency increases, particularly for $\Omega_{\rm ir}\gtrsim 1400,{\rm cm}^{-1}$, when the IR intensities are limited to $\delta n_{\rm max}\in\{1,2,3,4\}$. When $\delta n_{\rm max}>4$, the reduction in the energy gap can be enhanced further even at $\Omega_{\rm ir}=1400\,{\rm cm}^{-1}$ (not shown here).

In Fig.~\ref{figS6}, the $S(\omega;\phi_{\rm ir}=0)$ spectra are shown for IR pulse durations $\sigma_{\rm ir}\in\{2\pi\Omega_{\rm ir}^{-1},4\pi\Omega_{\rm ir}^{-1},6\pi\Omega_{\rm ir}^{-1}\}$ with $\Omega_{\rm ir}=1200\,{\rm cm}^{-1}$ and $\Delta=2 V_{12}=400\,{\rm cm}^{-1}$. For pulse durations longer than $\sigma_{\rm ir}=2\pi\Omega_{\rm ir}^{-1}$ (see Figs.~\ref{figS6}(b) and (c)), the shifts in the energy gaps between the main peaks in the $S(\omega;\phi_{\rm ir}=0)$ spectra induced by the IR pulse can become comparable to those obtained for $\sigma_{\rm ir}=2\pi\Omega_{\rm ir}^{-1}$ (see Fig.~\ref{figS6}(a), which is identical to Fig.~2(c) in the main text). However, this requires larger values of $\delta n_{\rm max}\gg 4$. Since the description of the intra-pigment vibrational modes as harmonic oscillators is valid when the number of phonons is not too large, these results indicate that a shorter pulse duration, corresponding to a broader IR frequency spectrum that excites a larger number of vibrational modes, is better suited to probe multimode vibronic effects in our IR-visible quantum control scheme. Additionally, a longer pulse duration requires a higher peak intensity $I_{\rm peak}$ of the IR pulse: in Fig.~\ref{figS6}(a), where $\sigma_{\rm ir}=2\pi\Omega_{\rm ir}^{-1}$, $I_{\rm peak}\approx 8.3\times 10^{11}\,{\rm W/cm^2}$ for $\delta n_{\rm max}=1$, whereas in Fig.~\ref{figS6}(c), where $\sigma_{\rm ir}=6\pi\Omega_{\rm ir}^{-1}$, $I_{\rm peak}\approx 7.7\times 10^{12}\,{\rm W/cm^2}$ for $\delta n_{\rm max}=20$. We note that even for a long pulse duration, the value of $\delta n_{\rm max}$ required to induce a sizable shift in the energy gap can be reduced when molecular systems with stronger vibronic couplings are considered (see Figs.~2(c) and (d) in the main text).

In Fig.~\ref{figS7}, the $S(\omega;\phi_{\rm ir})$ spectra are shown for four different time delays between the IR and visible pulses, $\tau_{\rm ir}=-m\sigma_{\rm ir}$ with $m\in\{3,4,5,6\}$. The spectra differ quantitatively depending on the time delay, but exhibit qualitatively similar features: the energy gap between the main peaks decreases as the IR pulse intensity increases.

In Fig.~\ref{figS8}, the $S(\omega;\phi_{\rm ir})$ spectra are shown for $\phi_{\rm ir}\in\{0,\pi/4,\pi/2,3\pi/4\}$ for the model parameters considered in Fig.~2(c) in the main text. It is notable that the $\phi_{\rm ir}$-dependence of the $S(\omega;\phi_{\rm ir})$ spectra is small, with minor differences in magnitudes. For randomly generated values of $\phi_{\rm ir}$, quantitatively similar $S(\omega;\phi_{\rm ir})$ spectra are obtained (not shown here). This implies that for the model parameters considered in the simulations, the $S_n(\omega)$ spectra measured at phase-matching directions ${\bf k}_{v}+n{\bf k}_{\rm ir}$ with $n\in\mathbb{Z}$, described in terms of the $S(\omega;\phi_{\rm ir})$ spectra by
\begin{align}
    S_n(\omega)=(2\pi)^{-1}\int_{0}^{2\pi}d\phi_{\rm ir} \,{\rm e}^{-{\rm i}n\phi_{\rm ir}}S(\omega;\phi_{\rm ir}),
\end{align}
are dominated by the $n=0$ component, whose amplitude is much larger than those of the $n\neq 0$ components (i.e., $|S_0(\omega)|\gg|S_{n}(\omega)|$ for $n\neq 0$). These results suggest that the energy-gap shifts by the IR pulse could be observed directly from the $S_{0}(\omega)$ spectra in experiments.

In Fig.~\ref{figS9}, the $S(\omega;\phi_{\rm ir}=0)$ spectra are shown for $\Delta=2 V_{12}=1200\,{\rm cm}^{-1}$, $\Omega_{\rm ir}=700\,{\rm cm}^{-1}$, and $\sigma_{\rm ir}=2\pi\Omega_{\rm ir}^{-1}$ when the total Huang-Rhys factor of the 116 intra-pigment modes is (a) $s_{\rm total}=\sum_{k=1}^{116} s_k \approx 0.2188$, as obtained from first-principles calculations, or (b) rescaled to the experimentally estimated value of $0.4682$ (i.e., $s_k\rightarrow (0.4682/0.2188) s_k$). The multimode vibronic effects and the IR pulse effects become stronger when the total Huang-Rhys factor is enhanced, as in Figs.~2(c) and (d) in the main text. We note that in experiments on isolated BChl{\it a} pigments~\cite{SM_ZazubovichJPCB2001}, 55 intra-pigment vibrational modes were identified, whose vibrational frequencies are not identical to those estimated in this work using first-principles methods. Therefore, the enhanced total Huang-Rhys factor should be considered as a scenario in which the vibronic couplings are stronger than predicted theoretically, rather than as a rigorous re-estimation of the Huang-Rhys factors $s_k$.

\subsection{Uncorrelated Static Disorder Model}

Here we provide additional simulation results obtained from the uncorrelated static disorder model (see Sec.~IV of the SM). As detailed in Ref.~\cite{SM_CaycedoNC2022}, uncorrelated static disorder in site energies $\epsilon_1$ and $\epsilon_2$ can be equivalently described by uncorrelated static disorder in the detuning $\xi_1=\epsilon_1-\epsilon_2$ and the average site energy $\xi_2=(\epsilon_1+\epsilon_2)/2$. When the site energies $\epsilon_1$ and $\epsilon_2$ are randomly generated from independent Gaussian distributions with the same standard deviation $\sigma_{\rm SD}$, the Gaussian static disorder in $\xi_1$ has a standard deviation of $\sqrt{2}\sigma_{\rm SD}$, while that in $\xi_2$ has a standard deviation of $\sigma_{\rm SD}/\sqrt{2}$. Since the excitonic splitting does not depend on the average site energy $\xi_2$, the disorder in $\xi_2$ leads to a Gaussian dephasing $\exp(-0.25\sigma_{\rm SD}^2 t^2)$ of the optical coherence dynamics determining the $S(\omega;\phi_{\rm ir})$ spectra. In contrast, the excitonic splitting depends on the site energy difference $\epsilon_1-\epsilon_2$, and therefore the ensemble average of the optical coherence dynamics over $\xi_1$ requires repeated numerical simulations, in addition to those required for the orientational average (see Sec.~V A in the SM).

In Fig.~\ref{figS10}, the $S(\omega;\phi_{\rm ir}=0)$ spectra computed based on the correlated and uncorrelated static disorder models are shown. Compared to the correlated static disorder case, the uncorrelated static disorder leads to larger energy gaps between the main peaks in the $S(\omega;\phi_{\rm ir}=0)$ spectra. This can be rationalized using the analytical form of the excitonic splitting, $\Delta=\sqrt{(\epsilon_1-\epsilon_2)^2+4 V_{12}^2}$. In the correlated disorder model, where $\epsilon_1=\epsilon_2$, the excitonic splitting is reduced to $2|V_{12}|$. In the uncorrelated disorder model, where $\epsilon_1$ can be different from $\epsilon_2$, the excitonic splitting can be larger than that in the correlated disorder model, i.e., $\Delta\ge 2|V_{12}|$. Therefore, the larger energy gaps between the main peaks in the $S(\omega;\phi_{\rm ir}=0)$ spectra are consistent with the increased excitonic splittings due to the uncorrelated static disorder. Nevertheless, the two disorder models lead to similar multimode vibronic effects: (i) In the absence of the IR pulse, the energy gap between the main absorption peaks becomes smaller (or larger) than the excitonic splitting, as shown in red, when the excitonic splitting is smaller (or larger) than the vibrational frequencies of the majority of the intra-pigment vibrational modes~\cite{SM_CaycedoNC2022}. (ii) When the IR pulse excites the off-resonant vibrational modes whose frequencies are higher (or lower) than the excitonic splitting, the energy gap between the main peaks in the $S(\omega;\phi_{\rm ir}=0)$ spectra decreases (or increases) further, as shown in yellow, green, blue, and black, relative to the linear absorption spectra in the absence of the IR pulse, shown in red.

\end{widetext}

\end{document}